%% file: iclr2027_conference.tex
\documentclass{article} 
\usepackage{iclr2027_conference,times}

\input{math_commands.tex}

\usepackage{hyperref}
\usepackage{url}
\usepackage{amsmath}
\usepackage{amssymb}
\usepackage{graphicx}
\usepackage{wrapfig}
\usepackage{booktabs}
\usepackage{multirow}
\usepackage{algorithm}
\usepackage{algpseudocode}
\usepackage{capt-of}
\usepackage{amsthm}
\usepackage{colortbl}
\usepackage{longtable}
\usepackage{array}
\newtheorem{aspectprop}{Proposition}[section]
\usepackage{placeins}

\renewcommand{\eqref}[1]{Eq.~(\ref{#1})}

\title{ASPECT: Agent-Specific Parameter-Efficient Core Tuning for Multi-Agent LLM Workflows}

\author{%
Yuanjun Li\textsuperscript{\rm 1,2}\thanks{Work done during internship at Li Auto Inc.}\hspace{0.35em},\enspace
Dapeng Li\textsuperscript{\rm 2,3},\enspace
Lingming Zeng\textsuperscript{\rm 2},\enspace
Shengtao Zhang\textsuperscript{\rm 2},\enspace
Rong Shen\textsuperscript{\rm 2}, \\
\bfseries
Mingchao Zhang\textsuperscript{\rm 1,2},\enspace
Lin Cheng\textsuperscript{\rm 2,5},\enspace
Yiqun Chen\textsuperscript{\rm 4},\enspace
Xin Xin\textsuperscript{\rm 1},\enspace
Bin Zhang\textsuperscript{\rm 5},\enspace
Zhiwei Xu\textsuperscript{\rm 1}\thanks{Corresponding author.} \\
\textsuperscript{\rm 1}Shandong University\quad
\textsuperscript{\rm 2}Li Auto Inc.\quad
\textsuperscript{\rm 3}Tsinghua University\quad
\textsuperscript{\rm 4}Renmin University of China \\
\textsuperscript{\rm 5}The Key Laboratory of Cognition and Decision Intelligence for Complex Systems, \\
\phantom{\textsuperscript{\rm 5}}Institute of Automation, Chinese Academy of Sciences \\
\texttt{liyuanjun@mail.sdu.edu.cn, zhiwei\_xu@sdu.edu.cn}%
}

\hypersetup{
  pdftitle={ASPECT: Agent-Specific Parameter-Efficient Core Tuning for Multi-Agent LLM Workflows},
  pdfauthor={Yuanjun Li, Dapeng Li, Lingming Zeng, Shengtao Zhang, Rong Shen, Mingchao Zhang, Lin Cheng, Yiqun Chen, Xin Xin, Bin Zhang, Zhiwei Xu}
}

\iclrfinalcopy
\begin{document}

\providecommand{\method}{\textsc{ASPECT}}

\maketitle
\lhead{Preprint}

\begingroup
\renewcommand{\thefootnote}{}
\endgroup

\begin{abstract}
Large language model multi-agent workflows increasingly use reinforcement learning to optimize specialized agents toward a shared system-level objective.
This raises a fundamental question of what should be shared across agents and what should remain agent-specific.
Existing parameter-sharing strategies either force multiple agents to update the same adaptation parameters or separate their adaptations entirely, creating a tension between parameter reuse and individual adaptation.
To this end, we propose \textbf{A}gent-\textbf{S}pecific \textbf{P}arameter-\textbf{E}fficient \textbf{C}ore \textbf{T}uning (\textbf{ASPECT}), which separates shared task-aligned adaptation structure from agent-specific parameter updates.
ASPECT constructs a shared adaptation space from task calibration data and assigns each agent a compact private core within this space.
This design allows agents to reuse common task structure while retaining distinct parameter adaptations and workflow-level coordination.
Extensive experiments on Math and Code tasks demonstrate that ASPECT achieves a stronger performance--parameter efficiency trade-off than representative parameter-sharing baselines, with over \textbf{90\% fewer} trainable parameters.
Our code is available at \url{https://github.com/MaoMaoLYJ/ASPECT}.
\end{abstract}

\section{Introduction}
\label{sec:introduction}

Large language models (LLMs) are increasingly organized into multi-agent systems, where different agents take on distinct roles within a shared workflow~\citep{tran2025multiagent,chen2024agentverse,qian2024chatdev}.
Their effectiveness often comes from task decomposition and role specialization, rather than simply increasing the number of agents~\citep{hong2024metagpt,chan2024chateval,smit2024mad}.
In most existing systems, such specialization is induced through prompts and interaction protocols while the underlying model parameters remain fixed~\citep{du2024debate,chen2024reconcile}.
Recent work has begun to optimize multi-agent workflows end to end through reinforcement learning (RL) with system-level rewards~\citep{zhang2026marti,zhao2026strongermas,chen2026unitymas}.
Once agents can adapt through training, a new question arises: 
\emph{what should be shared across agents, and what should remain agent-specific?}

Despite the shared objective, agents in the same workflow receive different local contexts and serve different functions~\citep{chen2026heterogeneous}. As a result, the same system-level reward can induce different learning signals for different agents. When multiple agents update the same parameters, these signals can conflict or become unbalanced~\citep{yu2020gradient,chen2018gradnorm}. A direct solution is to maintain a separately trainable LLM for each agent, which eliminates shared parameter updates but incurs substantial training and storage costs. Parameter-efficient fine-tuning offers a cheaper alternative by freezing the backbone and introducing lightweight Low-Rank Adaptation (LoRA) modules for policy optimization~\citep{hu2022lora,liao2025marft}. One common strategy is \textbf{workflow-level sharing}, where all agents update a single adaptation module. Such global sharing maximizes parameter reuse, but couples updates from agents with different roles and contexts. A more flexible alternative is \textbf{role-level sharing}, which assigns a separate adaptation module to each role. While this separates updates across roles, different instances of the same role still share adaptation parameters. Recent work has linked these two forms of sharing to \emph{role capture} and \emph{same-role gradient amplification}, respectively~\citep{zeng2026when}. At the finest granularity, \textbf{agent-level separation} assigns an independent adaptation module to each agent. Each agent requires a complete set of low-rank factors, while common task-specific structure remains unshared. These designs expose a tension: stronger sharing improves parameter reuse but restricts independent adaptation, whereas full separation provides greater freedom at the cost of sharing less adaptation structure.

What is missing is a way to reuse common task structure without forcing different agents to share the same adaptation parameters. Although agents may need different updates, their shared task distribution and system-level objective suggest that these updates may exhibit common task-specific structure. Prior work suggests that language-model adaptation often concentrates in a low-dimensional space~\citep{aghajanyan2021intrinsic}. This makes it possible to share a compact set of task-relevant update directions while allowing each agent to adapt differently within them. The remaining challenge is to identify a low-rank space aligned with the target task. Task gradients provide a practical way to construct such \emph{task-aligned spaces}~\citep{wang2025lorapro,wang2024loraga}. Recent studies further show that the resulting bases can remain fixed while only a compact set of parameters is optimized~\citep{ponkshe2024initialization}. Together, these findings suggest that agents can share a task-aligned adaptation space while learning distinct parameter updates within it.

\begin{wrapfigure}[15]{r}{0.50\textwidth}
    \vspace{-1\intextsep}
    \centering
    \includegraphics[width=\linewidth]{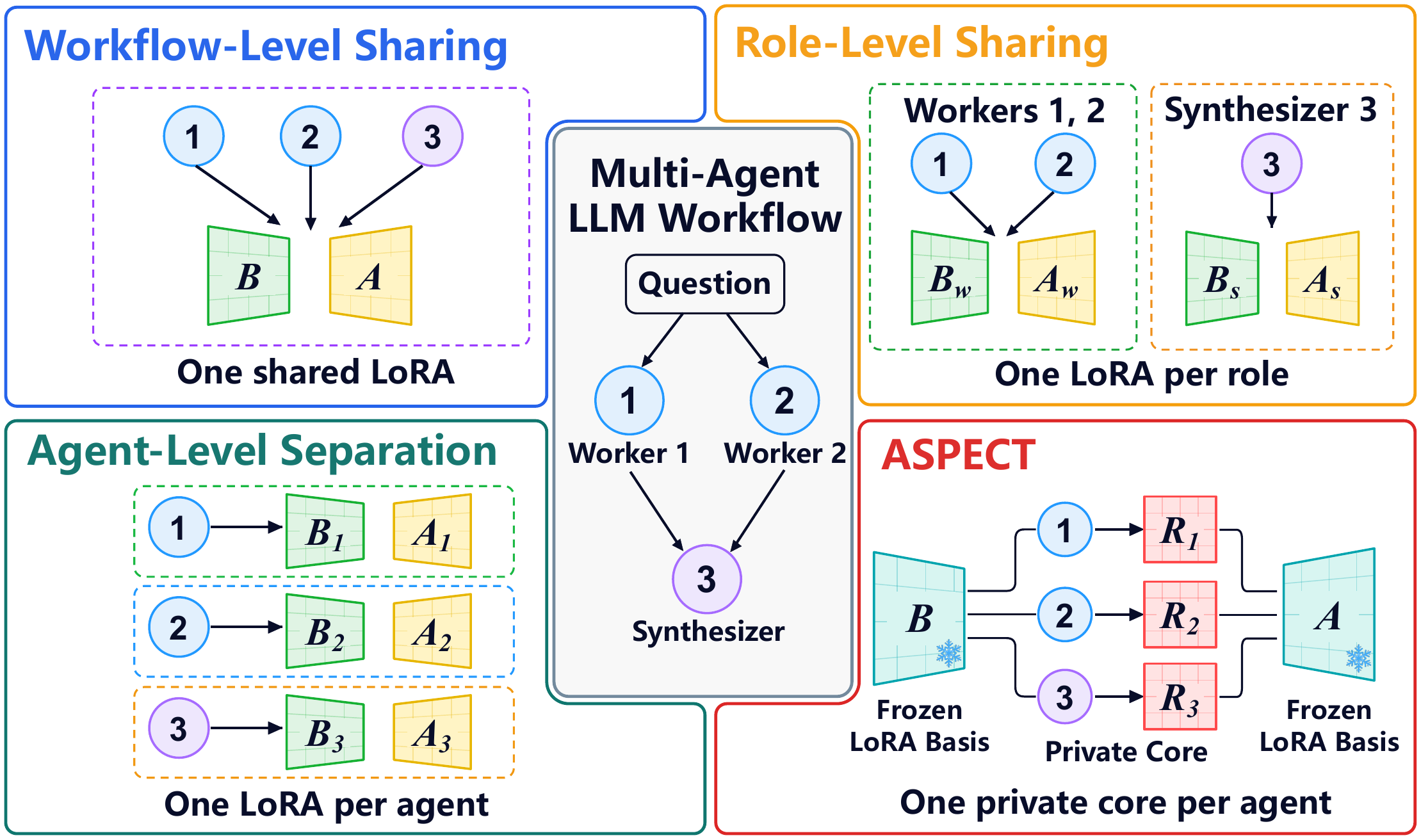}
    \vspace{-1.4\intextsep}
    \caption{Comparison of workflow-level sharing, role-level sharing, agent-level separation, and \method{} in a multi-agent LLM workflow.}
    \label{fig:headfigure}
\end{wrapfigure}

To realize this idea, we propose \textbf{A}gent-\textbf{S}pecific \textbf{P}arameter-\textbf{E}fficient \textbf{C}ore \textbf{T}uning (\textbf{\method{}}).
\method{} first estimates a task-specific update from a small calibration set.
It then applies truncated singular value decomposition (SVD)~\citep{svd} to extract low-rank bases that define a shared, task-aligned adaptation space.
The LLM backbone and the shared bases remain frozen during reinforcement learning.
Each agent optimizes only \emph{a compact private core}, which specifies its own parameter update within the task-aligned space.
We therefore interpret each core as \emph{an agent-specific coordinate matrix} over the shared bases.
This design reuses common task-level structure without forcing different agents to update the same parameters.
Figure~\ref{fig:headfigure} contrasts \method{} with workflow-level sharing, role-level sharing, and agent-level separation.
Meanwhile, agents continue to coordinate through workflow interactions and shared outcome rewards.
Our contributions are as follows:
\vspace{-5pt}
\begin{itemize}
    \item We propose \textbf{\method{}}, which separates a shared task-aligned adaptation space from agent-specific parameter updates.
    \item By optimizing only compact agent-specific core matrices while keeping the LLM backbone and shared bases frozen, \method{} achieves agent-specific adaptation with over \textbf{90\% fewer} trainable parameters than representative parameter-sharing baselines.
    \item Extensive experiments across Math and Code tasks, multiple model scales, and diverse workflows demonstrate a stronger overall performance--parameter efficiency trade-off than representative alternatives.
\end{itemize}

\section{Related Work}
\label{sec:related_work}

\noindent\textbf{RL-Trained Multi-Agent LLM Workflows.}
Recent frameworks have made multi-agent LLM workflows trainable through RL. MARTI integrates multi-agent interaction with distributed policy optimization~\citep{zhang2026marti}, while UnityMAS-O supports configurable workflows and parameter-sharing strategies~\citep{chen2026unitymas}. Joint training introduces challenges in both stability and efficiency. Dr.~MAS improves optimization stability through agent-specific advantage normalization~\citep{feng2026drmas}. To reduce computational demands, MARFT employs LoRA-based policy adaptation~\citep{liao2025marft}. However, how these adapters are shared across agents also matters, as different sharing strategies can introduce distinct optimization difficulties~\citep{zeng2026when}. \method{} addresses this issue by sharing frozen task-aligned adaptation structure while keeping each agent's trainable core private.

\noindent\textbf{Parameter Sharing in Multi-Agent Systems.}
Parameter sharing improves learning and parameter efficiency in multi-agent reinforcement learning (MARL), but complete sharing can limit specialization across roles or observations~\citep{terry2020revisiting}. Selective Parameter Sharing relaxes this constraint by grouping agents and sharing parameters only within groups~\citep{christianos2021selective}. At a finer granularity, SNP-PS constructs partially overlapping agent networks through structured pruning~\citep{kim2023pruning}. GradPS adapts the sharing structure by identifying and separating neurons affected by conflicting gradients~\citep{qin2025gradps}. HyperMARL instead generates agent-conditioned policy parameters through a shared hypernetwork~\citep{tessera2025hypermarl}. LoRASA adds agent-specific low-rank adapters to a shared policy backbone, allowing agents to specialize while retaining shared parameters~\citep{zhang2025lorasa}. Developed primarily for conventional MARL policies, these mechanisms are nontrivial to transfer to LLMs given their scale and architecture.

\noindent\textbf{Low-Rank and Task-Aligned Adaptation.}
LoRA freezes pretrained weights and represents task updates with two trainable low-rank factors~\citep{hu2022lora}. To further reduce trainable parameters, VeRA shares frozen random projections and learns compact scaling parameters~\citep{kopiczko2024vera}. LoRA-XS instead derives frozen bases from pretrained weights and optimizes a small core matrix~\citep{balazy2025loraxs}. Such parameter savings, however, do not ensure task alignment. LoRA-SB addresses this limitation by constructing the adaptation space from an approximate task-specific update~\citep{ponkshe2024initialization}. Whereas these methods focus on single-model adaptation, \method{} shares task-aligned structure across agents while preserving their distinct parameter updates.

\section{Preliminaries}
\label{sec:preliminaries}

\subsection{LLM-Based Multi-Agent Workflow Formulation}
\label{sec:multi-agent-workflows}

\begin{wrapfigure}[13]{r}{0.45\textwidth}
    \vspace{-0.2 in}
    \centering
    \includegraphics[width=\linewidth]{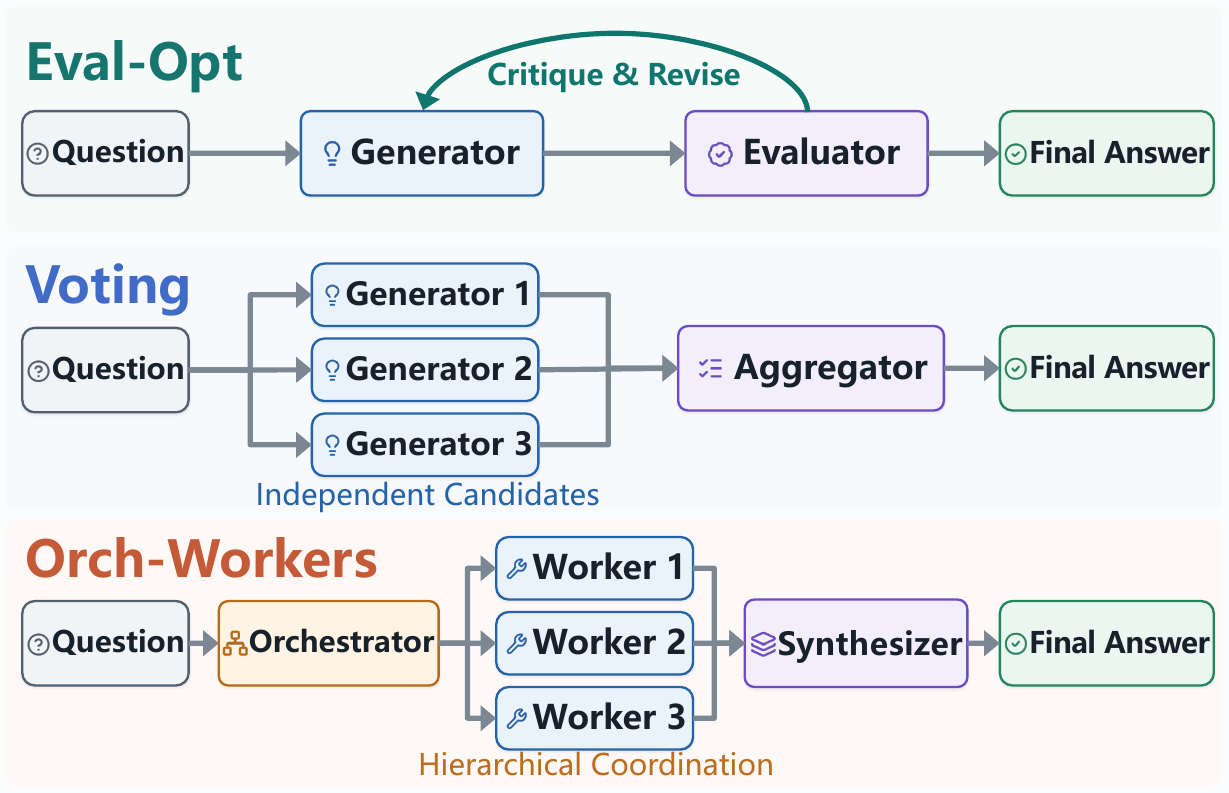}
    \vspace{-1.3\intextsep}
    \caption{Three representative multi-agent LLM workflows used in this study.}
    \label{fig:workflow-topologies}
\end{wrapfigure}
Given a task distribution $\mathcal{D}$, a task instance is denoted by $x\sim\mathcal{D}$.
The agent set is defined as $\mathcal{A}=\{1,\ldots,N\}$, and the role set as $\mathcal{C}=\{1,\ldots,C\}$.
A role mapping $\rho:\mathcal{A}\rightarrow\mathcal{C}$ assigns each agent $i$ to a role $\rho(i)$.
Multiple agent instances may share the same role.
A workflow is represented by a directed graph $\mathcal{W}=(\mathcal{A},\mathcal{E})$, where $\mathcal{E}$ specifies the permitted information flow and execution dependencies among agents.
The graph can represent sequential execution, parallel branches, and iterative feedback.

In this work, we focus on parameter-sharing workflows in which all agents are instantiated from the same pretrained LLM backbone and differ in their trainable adaptation parameters.
The shared backbone parameters are denoted by $\mathbf{W}_0$ and remain frozen during training.
The trainable adaptation parameters are organized into a set of blocks $\Theta=\{\theta_m\}_{m=1}^{M}$.
A parameter mapping $\phi:\mathcal{A}\rightarrow\{1,\ldots,M\}$ associates each agent $i$ with the policy $\pi_{\theta_{\phi(i)}}$.
Different choices of $\phi$ correspond to different parameter-sharing strategies across agents.
The dependence on the shared backbone $\mathbf{W}_0$ is omitted from the policy notation for clarity.

Executing the workflow on task $x$ produces a structured joint trajectory
\begin{equation}
    \tau=\left(x,\{i_t,h_t,y_t\}_{t=1}^{T}\right),
\end{equation}
where $t$ indexes an LLM invocation, $i_t$ denotes the invoked agent, $h_t$ is its local context, and $y_t$ is its generated response.
A workflow-level outcome reward $\mathcal{R}(\tau)$ is computed from the final answer.
This reward provides the learning signal for the trainable agent responses along the trajectory.
As illustrated in Figure~\ref{fig:workflow-topologies}, we consider three representative workflows following prior work~\citep{zeng2026when}.
\textbf{(i) Eval-Opt} follows an iterative refinement process, where a generator produces an answer and an evaluator provides feedback for subsequent revision.
\textbf{(ii) Voting} captures parallel exploration by allowing three same-role generators to independently produce candidate solutions, which are then reviewed by an aggregator to determine the final answer.
\textbf{(iii) Orch-Workers} represents hierarchical coordination, where an orchestrator assigns subtasks to three same-role workers and a synthesizer integrates their responses into the final answer.
Together, these workflows cover representative coordination patterns commonly used in existing multi-agent systems.

\subsection{Group Relative Policy Optimization}
\label{sec:grpo}

In this paper, the multi-agent workflow is optimized using Group Relative Policy Optimization (GRPO)~\citep{shao2024deepseekmath}.
For each task $x$, the old policies sample a group of $G$ complete workflow trajectories $\{\tau_g\}_{g=1}^{G}$.
Each trajectory $\tau_g$ receives a workflow-level outcome reward $\mathcal{R}_g=\mathcal{R}(\tau_g)$.
Then the corresponding group-normalized advantage is
\begin{equation}
    \widehat{A}_g
    =
    \frac{\mathcal{R}_g-\mu_{\mathcal{R}}}
    {\sigma_{\mathcal{R}}+\delta},
    \label{eq:grpo-advantage}
\end{equation}
where $\mu_{\mathcal{R}}$ and $\sigma_{\mathcal{R}}$ denote the mean and standard deviation of the rewards within the group, respectively.
The constant $\delta>0$ ensures numerical stability.
All trainable responses in the same trajectory share the corresponding advantage $\widehat{A}_g$.

For a token $a$ generated by agent $i$ under context $h$, the probability ratio between the current and old policies is
\begin{equation}
    \omega_{\Theta}(a\mid h,i)
    =
    \frac{
        \pi_{\theta_{\phi(i)}}(a\mid h)
    }{
        \pi_{\theta^{\mathrm{old}}_{\phi(i)}}(a\mid h)
    }.
    \label{eq:grpo-ratio}
\end{equation}
The ratio measures the change in token probability under the updated adaptation parameters.
The GRPO objective is
\begin{equation}
    \mathcal{J}(\Theta)
    = \mathbb{E}_{\mathrm{old}}\!\left[
        \min\!\left(
            \omega_{\Theta}\widehat{A},\,
            \operatorname{clip}(\omega_{\Theta},
            1-\epsilon_{\mathrm{low}},
            1+\epsilon_{\mathrm{high}})\widehat{A}
        \right)
    \right].
    \label{eq:grpo-objective}
\end{equation}
The expectation $\mathbb{E}_{\mathrm{old}}$ is taken over task samples and workflow trajectory groups generated by the old policies.
The variable $\widehat{A}$ denotes the trajectory-level advantage associated with the current token.
Clipping with $\epsilon_{\mathrm{low}}$ and $\epsilon_{\mathrm{high}}$ constrains excessively large policy updates.
To isolate the effect of parameter-sharing strategies and avoid introducing an additional regularization term, the reference-policy KL penalty is omitted in this study.

\subsection{Parameter-Efficient Fine-Tuning}
\label{sec:peft}

Parameter-efficient fine-tuning (PEFT) adapts pretrained models by optimizing a small subset of parameters. For a linear layer $\ell$ with frozen weights $\mathbf{W}_0^{(\ell)}\in\mathbb{R}^{d_{\mathrm{out}}\times d_{\mathrm{in}}}$, where $d_{\mathrm{in}}$ and $d_{\mathrm{out}}$ are its input and output dimensions, LoRA~\citep{hu2022lora} parameterizes the adapted weight as
\begin{equation}
    \mathbf{W}^{(\ell)}
    = \mathbf{W}_0^{(\ell)}+\gamma\mathbf{B}\mathbf{A},
    \label{eq:lora}
\end{equation}
where $\mathbf{A}\in\mathbb{R}^{r\times d_{\mathrm{in}}}$ and $\mathbf{B}\in\mathbb{R}^{d_{\mathrm{out}}\times r}$ are trainable factors, $r$ is the adaptation rank, and $\gamma$ is a scaling coefficient. The per-layer trainable parameter count is $r(d_{\mathrm{in}}+d_{\mathrm{out}})$.

LoRA-XS~\citep{balazy2025loraxs} further reduces this cost using the rank-$r$ truncated singular value decomposition (SVD)~\citep{svd} of the pretrained weights:
\begin{equation}
    \mathbf{W}_0^{(\ell)}
    \approx \mathbf{U}_r\mathbf{\Sigma}_r\mathbf{V}_r^\top.
    \label{eq:pretrained-svd}
\end{equation}
The matrices $\mathbf{U}_r$ and $\mathbf{V}_r$ contain the leading left and right singular vectors, and $\mathbf{\Sigma}_r$ contains their singular values, yielding a best rank-$r$ approximation in the Frobenius norm~\citep{eckart1936approximation}. LoRA-XS freezes $\mathbf{B}=\mathbf{U}_r\mathbf{\Sigma}_r$ and $\mathbf{A}=\mathbf{V}_r^\top$ and uses
\begin{equation}
    \mathbf{W}^{(\ell)}
    = \mathbf{W}_0^{(\ell)}+\gamma\mathbf{B}\mathbf{R}\mathbf{A}.
    \label{eq:loraxs}
\end{equation}
Only $\mathbf{R}\in\mathbb{R}^{r\times r}$ is trainable, requiring $r^2$ parameters per layer and restricting updates to the space defined by the frozen factors.

However, the pretrained weight directions may not align with downstream task updates. LoRA-SB~\citep{ponkshe2024initialization} instead estimates an initial full fine-tuning update from a small training subset and applies truncated SVD to construct task-aligned bases and initialize the core. Building on this construction, \method{} shares the task-aligned adaptation space across agents while retaining agent-specific parameter updates.

\section{Method}
\label{sec:method}

\begin{figure}[t]
    \centering
    \includegraphics[width=\linewidth]{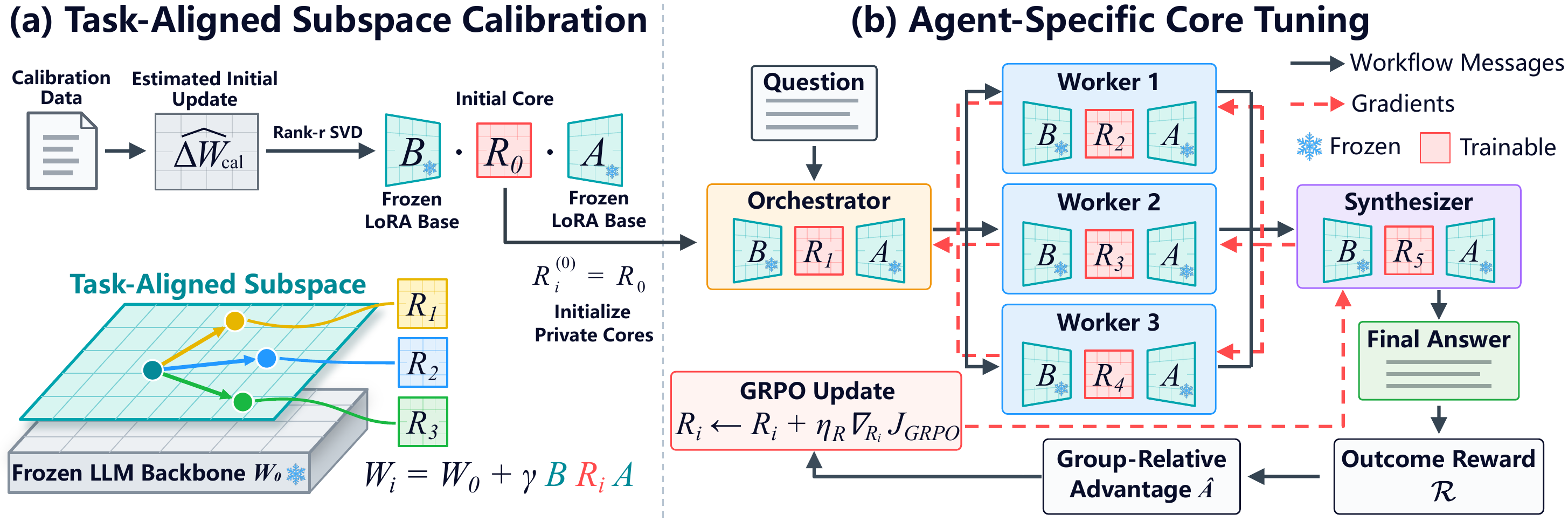}
    \vspace{-18pt}
    \caption{Overview of \method{}. \textbf{(a)} Task-aligned subspace calibration constructs shared bases and initializes private cores. \textbf{(b)} Agents in an Orch-Workers workflow collaborate through messages and optimize their private cores using shared rewards.}
    \vspace{-6pt}
    \label{fig:aspect-method}
\end{figure}

This section describes the design of \method{} and its components. \method{} separates shared task-aligned adaptation structure from agent-specific parameter updates. As illustrated in Figure~\ref{fig:aspect-method}, it estimates an initial task-specific update from calibration data and applies truncated SVD to obtain low-rank bases. These bases define a shared adaptation space and remain frozen across agents. Each agent optimizes a private core matrix that specifies its parameter update within this space. During RL, only the agent-specific cores are updated, while the LLM backbone and shared bases remain fixed. Implementation details are provided in Appendix~\ref{app:method-details}.

\subsection{Task-Aligned Subspace Calibration}
\label{sec:subspace-calibration}

First, \method{} constructs a shared task-aligned adaptation space that captures update directions relevant to the common task objective.
To this end, a small calibration subset $\mathcal{D}_{\mathrm{cal}}\subset\mathcal{D}_{\mathrm{train}}$ is sampled from the training data, where each example contains a question $x$ and its reference answer $y$.
The calibration data are then used to estimate a task-specific update that is shared as the reference structure for all agents.
The answer-level cross-entropy loss is defined as:
\begin{equation}
    \mathcal{L}_{\mathrm{cal}}(x,y;\mathbf{W}_0)
    =
    -\frac{1}{|\mathcal{T}_y|}
    \sum_{k\in\mathcal{T}_y}
    \log p_{\mathbf{W}_0}(y_k\mid x,y_{<k}),
    \label{eq:calibration-loss}
\end{equation}
where $\mathcal{T}_y$ indexes the answer tokens included in the loss.
For clarity, the following derivation considers an arbitrary adapted linear layer and omits the layer index $\ell$.
Its pretrained weight matrix is denoted by
$\mathbf{W}_0\in\mathbb{R}^{d_{\mathrm{out}}\times d_{\mathrm{in}}}$.
Calibration gradients are accumulated without modifying the pretrained backbone, and an approximation to the initial AdamW update~\citep{loshchilov2017decoupled} is constructed as:
\begin{equation}
    \widehat{\mathbf{G}}_{\mathrm{cal}}
    =
    \sum_{(x,y)\in\mathcal{D}_{\mathrm{cal}}}
    \nabla_{\mathbf{W}_0}
    \mathcal{L}_{\mathrm{cal}}(x,y),
    \qquad
    \widehat{\Delta\mathbf{W}}_{\mathrm{cal}}
    =
    -\eta\,
    \operatorname{sign}
    \left(
    \widehat{\mathbf{G}}_{\mathrm{cal}}
    \right),
\end{equation}
where $\eta$ controls the calibration step size and $\operatorname{sign}(\cdot)$ is applied element-wise.
The step size $\eta$ determines the overall magnitude of the estimated update, while $\operatorname{sign}(\cdot)$ retains only the direction of each gradient entry to form a scale-normalized update proxy.
This update serves only as a task-specific calibration signal and does not modify the pretrained weights.

To extract a compact set of directions that captures the estimated task-specific update, a low-rank decomposition is performed.
A rank-$r$ truncated SVD is then applied to the estimated update:
\begin{equation}
    \widehat{\Delta\mathbf{W}}_{\mathrm{cal}}
    \approx
    \mathbf{U}_r
    \mathbf{\Sigma}_r
    \mathbf{V}_r^\top.
\end{equation}
Based on this decomposition, the shared bases and initial core are defined as:
\begin{equation}
    \mathbf{B}=\mathbf{U}_r,
    \qquad
    \mathbf{A}=\mathbf{V}_r^\top,
    \qquad
    \mathbf{R}_0=\mathbf{\Sigma}_r.
\end{equation}
Specifically, $\mathbf{B}$ and $\mathbf{A}$ serve as the shared bases that define the task-aligned adaptation space, while $\mathbf{R}_0$ serves as the initial core and provides a common coordinate initialization for all agents. Consequently, $\mathbf{B}\mathbf{R}_0\mathbf{A}$ reconstructs the rank-$r$ approximation of the estimated task-specific update. The calibration procedure is applied independently to each adapted layer in the shared LLM backbone, yielding layer-specific shared bases and core initialization. Calibration is performed only once before RL, after which the bases are shared across agents and remain fixed throughout training.

\subsection{Agent-Specific Core Tuning}
\label{sec:core-optimization}

With the shared task-aligned bases fixed after calibration, \method{} introduces agent-specific adaptation through private core matrices. For each agent $i\in\mathcal{A}$, a private core $\mathbf{R}_i\in\mathbb{R}^{r\times r}$ is assigned to every adapted layer. All private cores share the same initialization, $\mathbf{R}_i^{(0)}=\mathbf{R}_0=\mathbf{\Sigma}_r$, but remain independent trainable parameters. The effective weight for agent $i$ at an adapted layer is
\begin{equation}
    \mathbf{W}_i
    = \mathbf{W}_0+\gamma\mathbf{B}\mathbf{R}_i\mathbf{A}.
    \label{eq:aspect-weight}
\end{equation}
The scaling coefficient is set to $\gamma=1$, ensuring that the initial adaptation reproduces the rank-$r$ approximation of the estimated task-specific update. The backbone and shared bases remain frozen throughout RL. Private cores remain separate even for same-role agents, such as the \emph{generators} in \emph{Voting} and the \emph{workers} in \emph{Orch-Workers}. Accordingly, the parameter mapping $\phi$ assigns each agent to its own adaptation parameters, with $\phi(i)=i$ and $\theta_i$ containing the private cores of agent $i$.

During RL, the private cores are optimized using the GRPO objective in~\eqref{eq:grpo-objective}. For a fixed sampled trajectory $\tau$, $\mathcal{J}_i$ denotes the objective terms contributed by responses from agent $i$. With sampled contexts and advantages fixed, the gradients with respect to the private cores satisfy
\begin{equation}
    \nabla_{\mathbf{R}_i}\mathcal{J}_i
    = \gamma\mathbf{B}^{\top}
    \left(\nabla_{\mathbf{W}_i}\mathcal{J}_i\right)
    \mathbf{A}^{\top},
    \qquad
    \frac{\partial\mathcal{J}_i}{\partial\mathbf{R}_j}
    = 0,
    \quad j\neq i.
    \label{eq:core-gradient}
\end{equation}
Each agent therefore updates only its own private cores, so gradients from different agents are not accumulated into the same trainable parameters. This property also holds for sequential workflows because gradients are not propagated through sampled messages between agents. Agents nevertheless continue to coordinate through workflow interactions and shared outcome rewards.

Schematically, GRPO updates each private core by gradient ascent:
\begin{equation}
    \mathbf{R}_i
    \leftarrow
    \mathbf{R}_i+\eta_R\nabla_{\mathbf{R}_i}\mathcal{J}_i,
    \label{eq:core-update}
\end{equation}
where $\eta_R$ denotes the learning rate for private core optimization. Each core acts as an agent-specific coordinate matrix, enabling distinct parameter updates within the shared task-aligned space. This compact parameterization substantially reduces the cost of agent-specific adaptation, which is analyzed in the following subsection. The formal properties are established in Appendix~\ref{app:theoretical-analysis}.

\subsection{Parameter Efficiency}
\label{sec:parameter-efficiency}

This section analyzes the trainable parameter cost under parameter-sharing strategies and quantifies the parameter efficiency of \method{}. For an adapted linear layer with rank $r$, different parameter-sharing strategies incur different trainable parameter costs. \emph{Workflow-level sharing} requires a single LoRA adapter, with $r(d_{\mathrm{in}}+d_{\mathrm{out}})$ trainable parameters. \emph{Role-level sharing} maintains one adapter per role, multiplying the parameter count by the number of roles. \emph{Agent-level separation} assigns a complete adapter to each agent. In contrast, \method{} assigns each agent a private $r\times r$ core matrix while sharing the frozen task-aligned bases. The per-layer parameter counts $P$ are
\begin{equation}
P_{\mathrm{workflow}}=r(d_{\mathrm{in}}+d_{\mathrm{out}}),\;
P_{\mathrm{role}}=|\mathcal{C}|\,r(d_{\mathrm{in}}+d_{\mathrm{out}}),\;
P_{\mathrm{agent}}=|\mathcal{A}|\,r(d_{\mathrm{in}}+d_{\mathrm{out}}),\;
P_{\method{}}=|\mathcal{A}|\,r^2.
\label{eq:parameter-counts}
\end{equation}
The quantities $|\mathcal{A}|$ and $|\mathcal{C}|$ denote the numbers of agents and roles, respectively.
Full-model parameter counts are obtained by summing the corresponding costs over all adapted layers.
This comparison highlights that \method{} retains agent-specific adaptation while reducing its per-agent trainable cost from $r(d_{\mathrm{in}}+d_{\mathrm{out}})$ for a complete LoRA adapter to only $r^2$ per adapted layer.

\begin{table}[t]
\vspace{-6pt}
\centering
\caption{Validation accuracy (\%) across tasks, models, and workflows; methods report peak accuracy among checkpoints evaluated within the 200 training steps. Base is evaluated without training. Bold marks the best result per row. Average gives the per-method mean value across configurations.}
\vspace{5pt}
\label{tab:main-results}
\small
\setlength{\tabcolsep}{7pt}
\renewcommand{\arraystretch}{1.18}
\begin{tabular}{@{}lllccccc@{}}
\toprule
\textbf{Task} & \textbf{Model} & \textbf{Workflow} & \textbf{Base} & \textbf{WS} & \textbf{RS} & \textbf{AS} & \textbf{ASPECT (ours)} \\
\midrule
\multirow{9}{*}{Math} & \multirow{3}{*}{Qwen3-0.6B}
& Eval-Opt & 10.69 & 21.25 & \textbf{38.67} & 37.25 & 29.04 \\
& & Voting & 11.19 & 24.08 & 26.20 & 25.57 & \textbf{27.05} \\
& & Orch-Workers & 12.68 & 32.86 & 29.82 & 30.10 & \textbf{33.14} \\
\addlinespace[4pt]
& \multirow{3}{*}{Qwen3-1.7B}
& Eval-Opt & 26.70 & 42.42 & 53.82 & \textbf{56.94} & \textbf{56.94} \\
& & Voting & 30.67 & 43.13 & 49.01 & 43.48 & \textbf{52.27} \\
& & Orch-Workers & 32.15 & 41.01 & 51.63 & 49.72 & \textbf{62.46} \\
\addlinespace[4pt]
& \multirow{3}{*}{Qwen3-4B}
& Eval-Opt & 48.37 & 65.37 & 73.73 & \textbf{76.13} & 69.69 \\
& & Voting & 52.76 & 56.16 & 65.37 & \textbf{68.56} & 58.71 \\
& & Orch-Workers & 54.18 & 70.75 & 71.46 & 70.33 & \textbf{74.22} \\
\midrule
\multirow{9}{*}{Code} & \multirow{3}{*}{Qwen3-0.6B}
& Eval-Opt & 7.90 & 11.70 & 17.20 & \textbf{18.10} & 15.30 \\
& & Voting & 7.30 & \textbf{12.50} & 12.40 & \textbf{12.50} & 12.00 \\
& & Orch-Workers & 7.30 & 13.00 & \textbf{15.00} & 12.10 & 13.70 \\
\addlinespace[4pt]
& \multirow{3}{*}{Qwen3-1.7B}
& Eval-Opt & 16.30 & 19.60 & 25.80 & 24.10 & \textbf{29.40} \\
& & Voting & 17.40 & 20.90 & 20.40 & 20.40 & \textbf{22.00} \\
& & Orch-Workers & 15.80 & 19.50 & 19.00 & 18.60 & \textbf{27.10} \\
\addlinespace[4pt]
& \multirow{3}{*}{Qwen3-4B}
& Eval-Opt & 26.70 & 32.20 & 39.70 & 38.80 & \textbf{45.00} \\
& & Voting & 27.70 & 32.70 & 36.50 & 31.90 & \textbf{41.70} \\
& & Orch-Workers & 28.30 & 33.70 & 38.00 & 40.10 & \textbf{46.60} \\
\midrule
\rowcolor[gray]{0.9}
\multicolumn{3}{l}{\textbf{Average}}
& 24.12 & 32.94 & 37.98 & 37.48
& \multicolumn{1}{>{\columncolor[gray]{0.94}[\tabcolsep][0pt]}c@{}}{\textbf{39.80}} \\
\bottomrule
\end{tabular}
\vspace{6pt}

\centering
\makebox[\linewidth][c]{%
\begin{minipage}[t]{0.50\linewidth}
\vspace{0pt}
\centering
\setlength{\abovecaptionskip}{0pt}
\setlength{\belowcaptionskip}{7pt}
\captionof{table}{Trainable parameters in millions (M) for each model scale, workflow, and method. All methods use rank $r=64$. Frozen backbone weights are excluded.}
\label{tab:trainable-parameters}

\small
\setlength{\tabcolsep}{3pt}
\renewcommand{\arraystretch}{1.12}
\resizebox{0.97\linewidth}{!}{%
\begin{tabular}{@{}llcccc@{}}
\toprule
\textbf{Model} & \textbf{Workflow} & \textbf{WS} & \textbf{RS} & \textbf{AS} & \textbf{ASPECT} \\
\midrule
\multirow[c]{3}{*}{Qwen3-0.6B}
& Eval-Opt     & 40.37 & 80.74  & 80.74  & \textbf{1.61} \\
& Voting       & 40.37 & 80.74  & 161.48 & \textbf{3.21} \\
& Orch-Workers & 40.37 & 121.11 & 201.85 & \textbf{4.01} \\
\addlinespace[5pt]
\multirow[c]{3}{*}{Qwen3-1.7B}
& Eval-Opt     & 69.73 & 139.46 & 139.46 & \textbf{1.61} \\
& Voting       & 69.73 & 139.46 & 278.92 & \textbf{3.21} \\
& Orch-Workers & 69.73 & 209.19 & 348.65 & \textbf{4.01} \\
\addlinespace[5pt]
\multirow[c]{3}{*}{Qwen3-4B}
& Eval-Opt     & 132.12 & 264.24 & 264.24 & \textbf{2.06} \\
& Voting       & 132.12 & 264.24 & 528.48 & \textbf{4.13} \\
& Orch-Workers & 132.12 & 396.36 & 660.60 & \textbf{5.16} \\
\bottomrule
\end{tabular}%
}
\end{minipage}%
\begin{minipage}[t]{0.50\linewidth}
\vspace{0pt}
\centering
\includegraphics[width=0.97\linewidth]{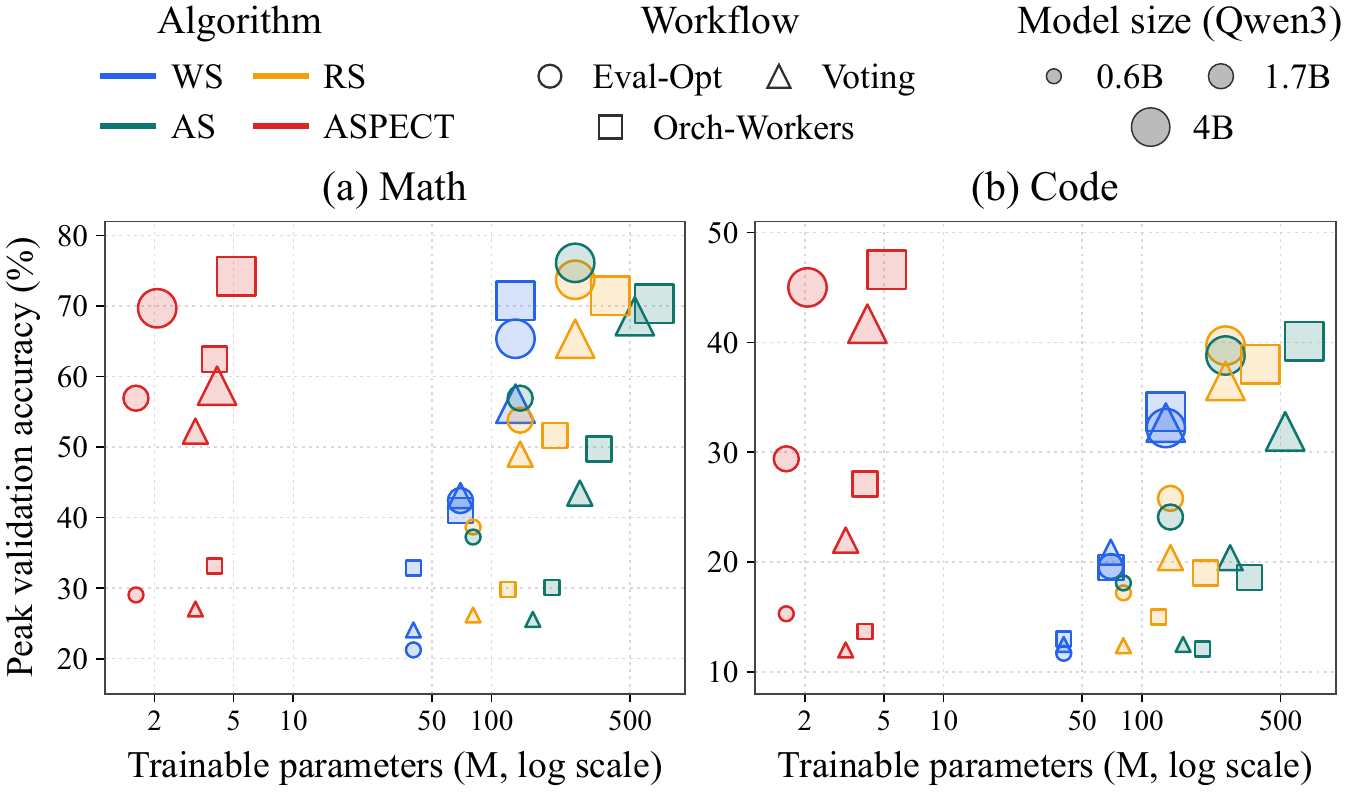}
\setlength{\abovecaptionskip}{3pt}
\captionof{figure}{ASPECT versus baselines: peak validation accuracy against trainable parameters across model scales and workflows on Math (left) and Code (right).}
\label{fig:parameter-performance}
\end{minipage}%
}
\par\vspace{-10pt}
\end{table}

\section{Experiments}
\label{sec:experiments}

\subsection{Experimental Setup}
\label{sec:experimental-setup}

\noindent\textbf{Tasks and Datasets.}
We evaluate mathematical reasoning (\emph{Math}) on DAPO-Math~\citep{yu2025dapo} with 12,704 training and 1,412 validation problems, and code generation (\emph{Code}) on DeepCoder~\citep{luo2025deepcoder} with 13,995 training and 1,000 validation problems. These tasks provide complementary settings for evaluating multi-agent reasoning and collaboration. All methods use identical dataset splits to ensure a consistent comparison.

\noindent\textbf{Models and Workflows.}
We use \emph{Qwen3-0.6B}, \emph{Qwen3-1.7B}, and \emph{Qwen3-4B}~\citep{yang2025qwen3} to examine performance across model scales. Each model is evaluated with the Eval-Opt, Voting, and Orch-Workers workflows defined in Section~\ref{sec:multi-agent-workflows}. All agents within a workflow use the same pretrained backbone, which remains frozen across all methods.

\noindent\textbf{Baselines.}
We compare ASPECT with three baselines: \emph{Workflow-Level Sharing (WS)}, \emph{Role-Level Sharing (RS)}, and \emph{Agent-Level Separation (AS)}. WS trains one LoRA adapter shared by all agents, whereas RS trains a separate adapter for each role. Under RS, multiple instances of the same role still share their adapter. AS assigns an independent LoRA adapter to each agent instance, including those with the same role. In contrast, ASPECT shares frozen task-aligned LoRA bases while training a compact private core for each agent instance.

\noindent\textbf{Evaluation Metrics.}
We report \emph{training success rate} and \emph{validation accuracy}. Training success rate is the fraction of sampled workflow trajectories whose final outputs are correct in each training batch. Checkpoints are saved every 10 steps and evaluated on the complete validation set, with one workflow execution per problem. Validation accuracy measures the fraction of correct final outputs: Math answers are checked against reference answers using the task verifier, while Code solutions must pass all retained hidden tests. Each experiment runs for 200 training steps. In the training success rate plots, faint lines show raw values, while solid lines show a 10-step average. Detailed training configurations are provided in Appendix~\ref{hyperparameter}.

\subsection{Main Results}
\label{sec:main-results}

Table~\ref{tab:main-results} reports peak validation accuracy within the 200 training steps across 72 experimental configurations covering two tasks, three model scales, three workflows, and four methods. \method{} achieves the best performance in most task--model--workflow combinations and the highest average performance across all combinations. Its advantages extend across both tasks and multiple model scales and workflows, rather than being confined to a single setting. The overall results support sharing task-aligned adaptation structure while retaining private agent-specific updates. Complete learning curves and additional experimental analyses are provided in Appendix~\ref{app:additional-results}.

\subsection{Parameter Efficiency}
\label{sec:parameter-efficiency-analysis}

Table~\ref{tab:trainable-parameters} reports the trainable parameter counts of WS, RS, AS, and \method{} across model scales and workflows. \method{} consistently uses substantially fewer trainable parameters than all three baselines, retaining independent adaptation through compact private cores rather than complete LoRA adapters. As shown in Figure~\ref{fig:parameter-performance}, it achieves higher average peak validation accuracy despite this smaller parameter budget, demonstrating a favorable performance--parameter efficiency trade-off.

\subsection{Ablation Study}
\label{sec:ablation}

We evaluate the effect of task-aligned subspace calibration (TSC) on Qwen3-1.7B Math across all three workflows. The variant \textbf{\method{} (w/o TSC)} constructs \emph{frozen LoRA bases from pretrained backbone weights and randomly initializes its private cores}. In contrast, \method{} derives both the bases and core initialization from an estimated task-specific update. \method{} (w/o TSC) retains the same core-only trainable structure.

\begin{figure}[h]
    \centering
    \vspace{-5pt}
    \includegraphics[width=\linewidth]{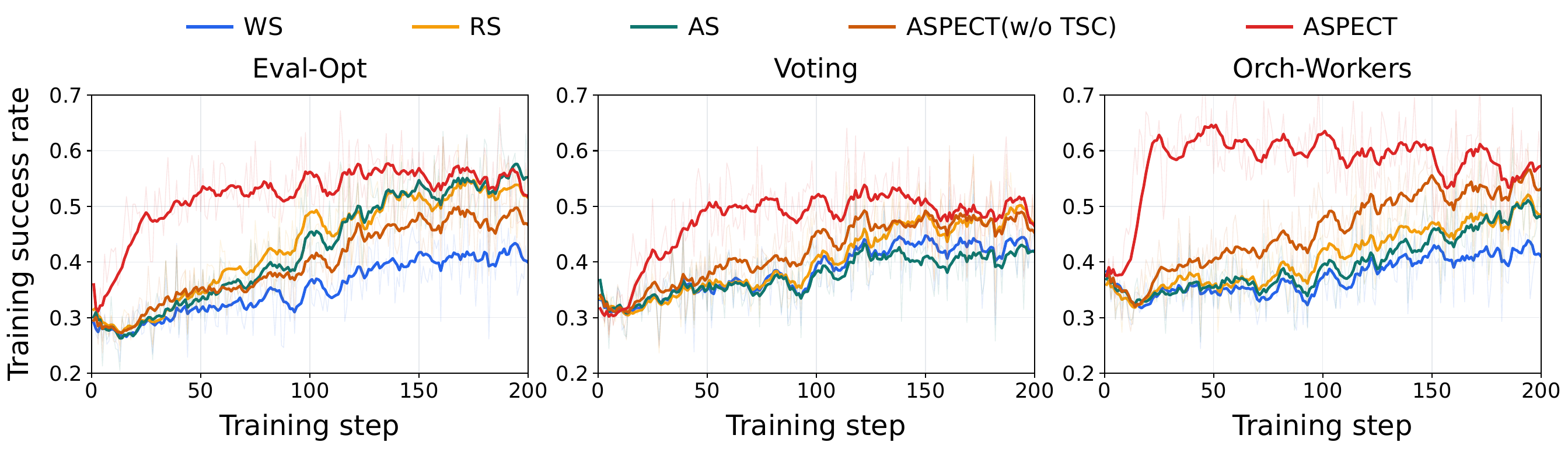}
    \vspace{-18pt}
    \caption{Task-aligned subspace calibration ablation on Qwen3-1.7B Math across three workflows.}
    \label{fig:task-calibration-ablation}
    \vspace{-10pt}
\end{figure}

As shown in Figure~\ref{fig:task-calibration-ablation}, \method{} (w/o TSC) achieves competitive performance with substantially fewer trainable parameters than the three baselines, supporting the effectiveness of agent-specific core tuning. The complete \method{} shows larger early-stage gains in training success rate than \method{} (w/o TSC). These improvements demonstrate the effectiveness of task-aligned subspace calibration, particularly in accelerating early learning.

\subsection{Training Dynamics and Stability}
\label{sec:training-stability}

\begin{figure}[h]
    \centering
    \vspace{-5pt}
    \includegraphics[width=\linewidth]{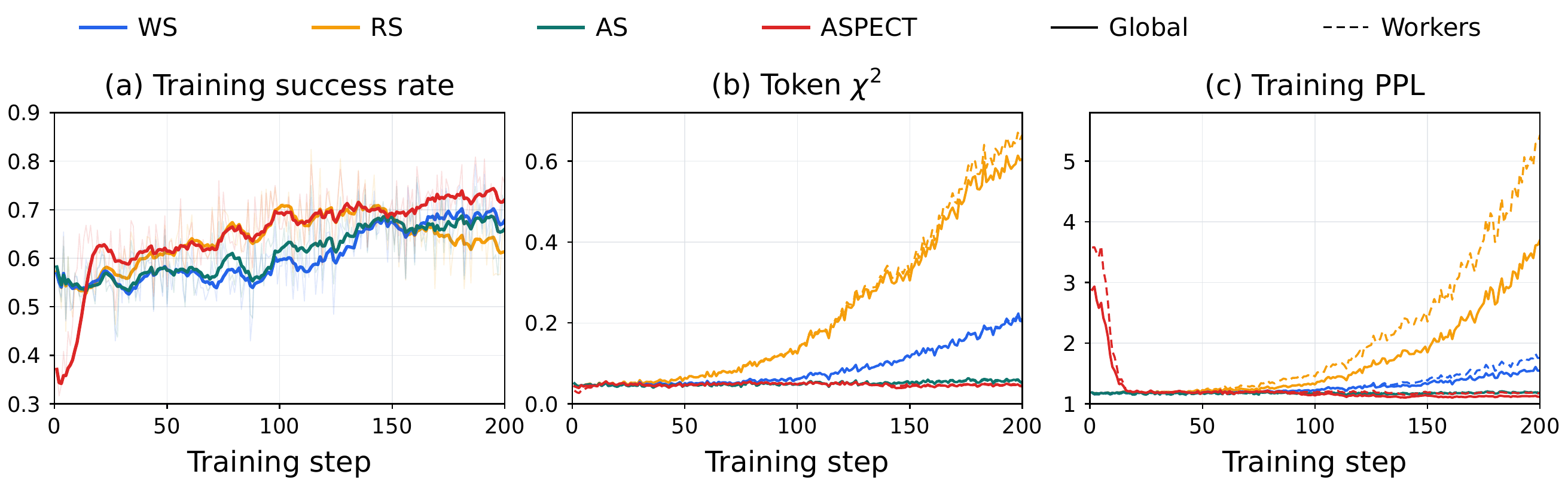}
    \vspace{-10pt}
    \caption{Training stability of all methods on Qwen3-4B Math under Orch-Workers. \textbf{(a)} Training success rate. \textbf{(b)} Training-rollout policy mismatch measured by token-level $\chi^2$. \textbf{(c)} Perplexity on sampled trajectories. Solid and dashed diagnostic curves indicate global and worker-level metrics.}
    \label{fig:training-stability}
    \vspace{-5pt}
\end{figure}

Figure~\ref{fig:training-stability} compares training dynamics on Qwen3-4B Math under Orch-Workers. Token-level $\chi^2$ is computed by averaging the squared ratios of training-side recomputed token probabilities to rollout-recorded probabilities over valid response tokens and subtracting one, measuring training--rollout policy mismatch. Training perplexity (PPL) is computed by exponentiating each response's mean negative token log-probability under the training policy and averaging across responses. RS exhibits progressively increasing policy mismatch and perplexity, accompanied by declining training success rate in later stages, while WS shows more moderate but persistent increases in both diagnostics. Their worker-level metrics closely track or exceed the global values. AS maintains low and stable diagnostics, consistent with its isolation of trainable parameters across agent instances. After an initial transient, \method{} achieves similarly stable diagnostics and a higher late-stage training success rate while using less than 1\% of AS's trainable parameters. These results highlight the benefits of agent-specific core tuning for both training stability and parameter efficiency.

\subsection{Analysis of Core Sharing}
\label{sec:core-sharing}

\begin{figure}[h]
    \centering
    \vspace{0pt}
    \includegraphics[width=0.7\linewidth]{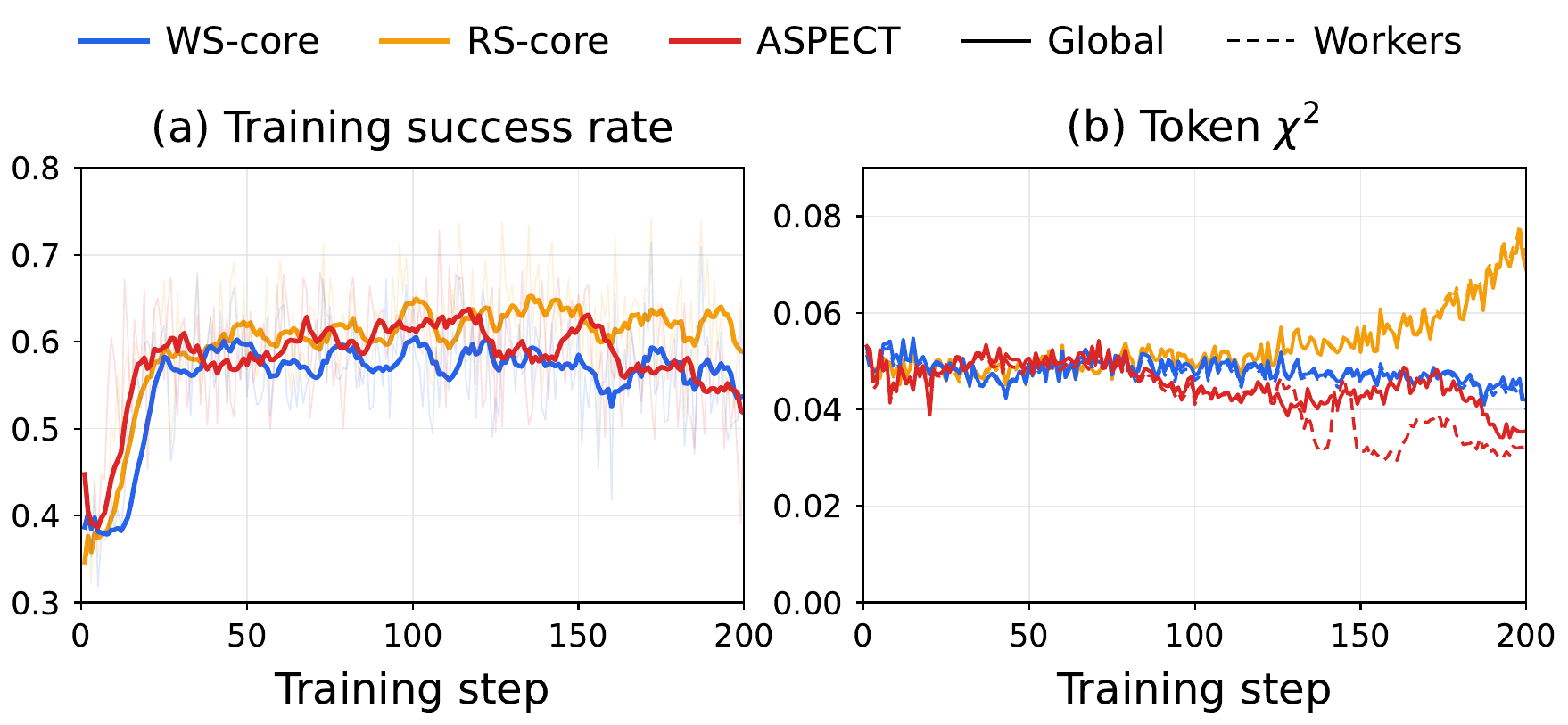}
    \vspace{-5pt}
    \caption{Core sharing on Qwen3-1.7B Math under Orch-Workers. \textbf{(a)} Training success rate. \textbf{(b)} Training--rollout policy mismatch measured by token-level \(\chi^2\). Solid and dashed diagnostic curves indicate global and worker-level metrics.}
    \label{fig:core-sharing}
    \vspace{-5pt}
\end{figure}

To test whether private cores matter when all agents adapt within the same task-aligned subspace, we compare WS-core (one core per workflow), RS-core (one core per role), and \method{} (one core per agent) on Qwen3-1.7B Math under Orch-Workers. All three use the same frozen bases, initial core values, and hyperparameters. In Figure~\ref{fig:core-sharing}(a), WS-core is generally less competitive in training success, while RS-core and \method{} show broadly comparable performance. However, Figure~\ref{fig:core-sharing}(b) shows that RS-core's token-level \(\chi^2\) rises sharply and at an increasing rate late in training. In contrast, \method{} achieves competitive training success while maintaining more stable agreement between the training and rollout policies.

\ifdim\dimexpr\pagegoal-\pagetotal\relax<18\baselineskip
  \newpage
\fi
\subsection{Analysis of Core Initialization}
\label{sec:core-initialization}
\vspace{-20pt}
\noindent
\begin{wrapfigure}[16]{r}{0.50\textwidth}
    \vspace{\dimexpr-\intextsep+11.5pt\relax}
    \centering
    \includegraphics[width=\linewidth]{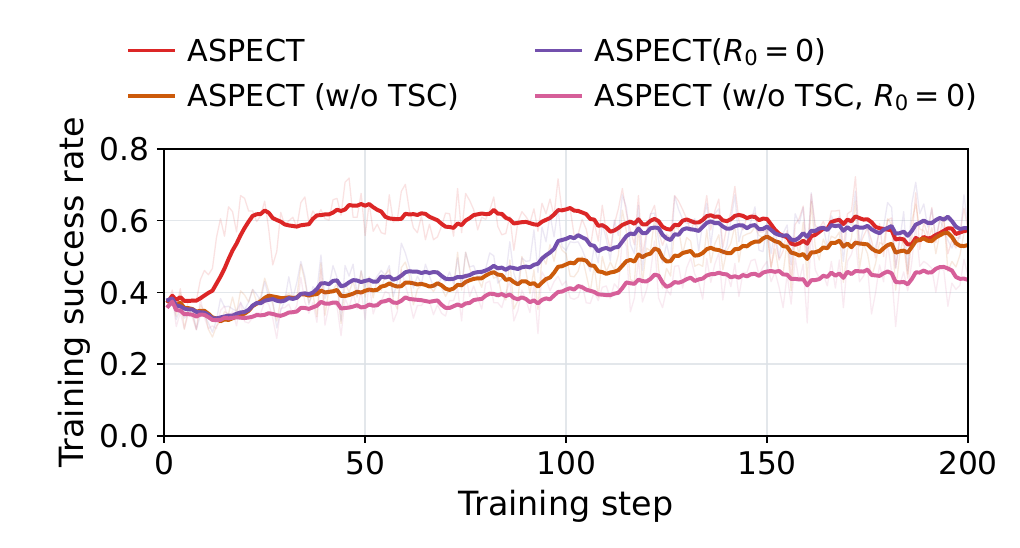}
    \vspace{-1.4\intextsep}
    \caption{Training success rate under different LoRA basis and core initializations on Qwen3-1.7B Math under Orch-Workers. The w/o TSC variants use LoRA bases derived from pretrained weights, and \(R_0=0\) denotes zero initialization of the core matrices.}
    \label{fig:core-initialization}
\end{wrapfigure}

To distinguish the contributions of task-aligned subspace calibration (TSC) and nonzero core initialization, we compare four variants on Qwen3-1.7B Math under Orch-Workers, training only the private cores with rank 64 and a learning rate of \(2\times10^{-4}\). Figure~\ref{fig:core-initialization} shows the training success curves. At their respective best checkpoints, the nonzero-initialized variants achieve higher validation accuracy than their zero-initialized counterparts, both with TSC (62.46\% vs.\ 59.49\%) and without TSC (55.31\% vs.\ 44.19\%). Likewise, task-aligned bases outperform bases derived from pretrained weights under both initialization settings. These results highlight the importance of both core initialization and TSC to \method{}'s performance.\par

\subsection{Agent-Specific Core Evolution}
\label{sec:core-analysis}

\begin{figure}[h]
    \centering
    \vspace{-7pt}
    \includegraphics[width=\linewidth]{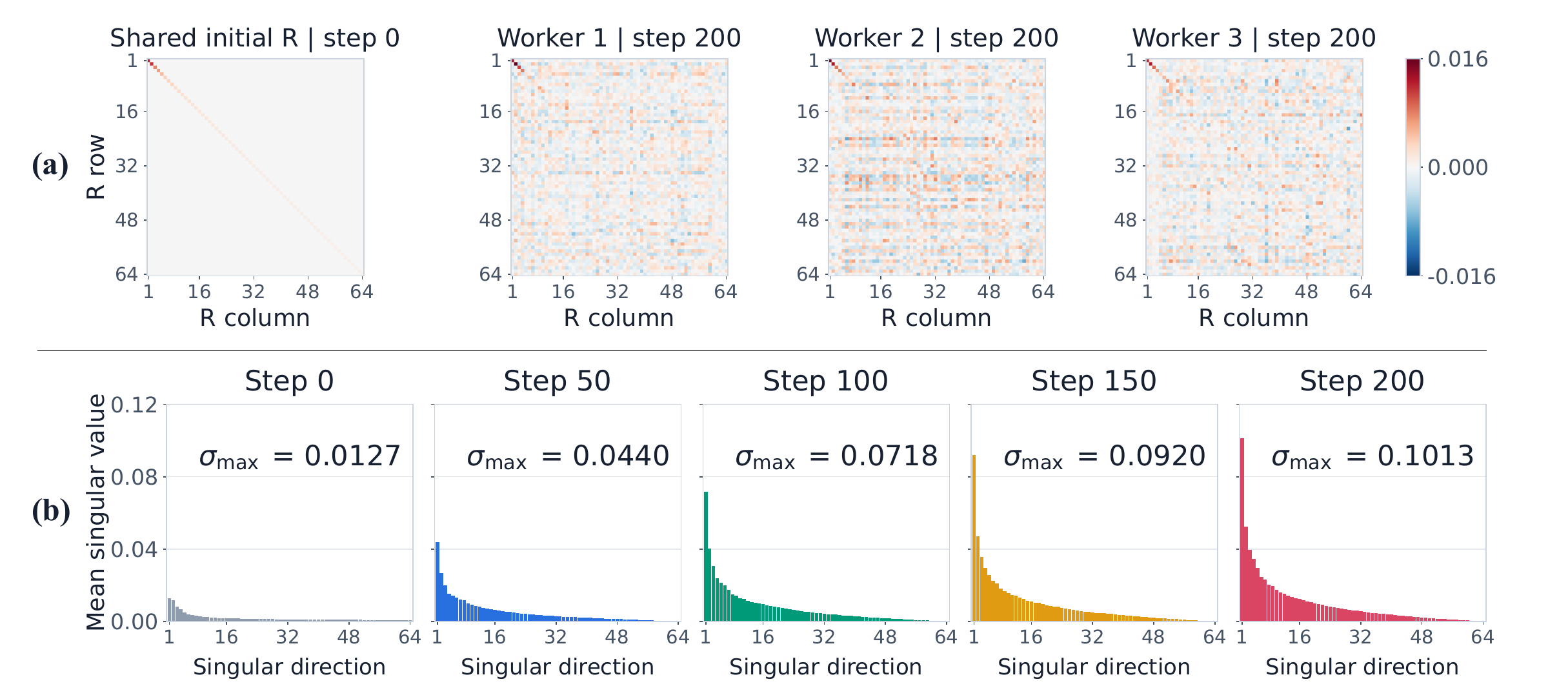}
    \vspace{-18pt}
    \caption{Agent-specific core evolution in Qwen3-1.7B on Math under Orch-Workers, using cores from the same layer. \textbf{(a)} The shared initialization and three worker cores at step 200, with a common color scale. \textbf{(b)} Evolution of the singular values of $\mathbf{R}_i$ averaged across workers at five checkpoints.}
    \label{fig:agent-specific-cores}
\end{figure}

Figure~\ref{fig:agent-specific-cores} examines three same-role workers at a fixed query-projection layer of Qwen3-1.7B on Math under Orch-Workers. Despite identical initialization and shared frozen bases, the workers develop distinct core matrices after 200 training steps. Meanwhile, the mean leading singular value increases from 0.0127 to 0.1013, while the mean energy share of the leading component rises from 28.0\% to 46.2\%. This spectral concentration is qualitatively consistent with rank-1 dominance in RL-induced LLM weight updates~\citep{cai2026predictability} and policy learning along a few major parameter directions~\citep{tang2024ladder}. Together, these visualizations show that workers learn different core matrices within the shared subspace while their core spectra develop stronger dominant components.

\vspace{-5pt}
\subsection{Practical Resource Efficiency}
\label{sec:practical-resource-efficiency}
\vspace{-24pt}
\noindent%
\begin{wraptable}{r}{0.50\textwidth}
    \vspace{-0.4\intextsep}
    \centering
    \small
    \caption{Resource usage with 16 agents.}
    \vspace{3pt}
    \label{tab:resource-efficiency}
    \begingroup
    \setlength{\tabcolsep}{3pt}
    \begin{tabular*}{\linewidth}{@{\extracolsep{\fill}}lcc@{}}
        \toprule
        \textbf{Metric} & \textbf{AS} & \textbf{\method{}} \\
        \midrule
        Private trainable params & 7.88 GiB & \textbf{63 MiB} \\
        GPU Adam states & 15.75 GiB & \textbf{126 MiB} \\
        Resident training tensors & 39.10 GiB & \textbf{15.66 GiB} \\
        Mean weight sync time & 163.23 s & \textbf{121.66 s} \\
        \bottomrule
    \end{tabular*}
    \endgroup
    \vspace{-7pt}
\end{wraptable}%

To test whether parameter savings reduce GPU memory use in practice, we compare AS and \method{} on the AgentsNet maximal matching task~\citep{grotschla2025agentsnet}, using Qwen3-4B with rank 64 on a single NVIDIA A100 (80 GiB). With 16 agents, both methods train successfully. As shown in Table~\ref{tab:resource-efficiency}, \method{} substantially reduces GPU memory use for private trainable parameters and GPU Adam states, and uses 59.9\% less memory for resident training tensors and reduces mean weight synchronization time by 25.5\%. With 32 agents, AS runs out of GPU memory during its weight synchronization, whereas \method{} completes training successfully. At the sampled device-memory peak, \method{}'s estimated GPU memory footprint is only 38.56~GiB.\par

\vspace{-2pt}
\section{Conclusion}
\label{sec:conclusion}
\vspace{-2pt}

We presented \method{} for parameter-efficient reinforcement learning in multi-agent LLM workflows. It shares frozen task-aligned low-rank bases while training compact private cores, preserving agent-specific updates and workflow collaboration. Experiments on Math and Code across model scales and workflows demonstrate a favorable performance--parameter efficiency trade-off, with over 90\% fewer trainable parameters than the three baselines: workflow-level sharing, role-level sharing and agent-level separation. Ablations support the benefits of both agent-specific core tuning and task-aligned subspace calibration. Training diagnostics indicate more stable learning dynamics, while core visualizations show distinct agent-specific adaptations with stronger dominant spectral components. Future work will explore adaptive subspace calibration and extend \method{} to larger, dynamically structured multi-agent workflows.

\subsection*{AI Use Statement}

We used generative AI tools to polish the language and improve the readability of the manuscript. The authors reviewed all AI-assisted revisions and take full responsibility for the final content.

\subsection*{Reproducibility Statement}

The method is described in Section~\ref{sec:method}, with the training procedure and GRPO implementation detailed in Appendix~\ref{app:method-details}. Section~\ref{sec:experimental-setup} specifies the datasets, pretrained models, workflows, and evaluation protocol. Hyperparameters and initialization settings are provided in Appendix~\ref{hyperparameter}, while software dependencies and computational resources are documented in Appendix~\ref{app:implementation}. The assumptions and proofs underlying the theoretical properties are presented in Appendix~\ref{app:theoretical-analysis}. The supplementary material includes source code, workflow prompts, and instructions for data preparation, calibration, training, and evaluation.

\bibliography{iclr2027_conference}
\bibliographystyle{iclr2027_conference}

\newpage
\appendix
\section*{Appendix}
\section{Method Details}
\label{app:method-details}

\subsection{Table of Notation}
\label{app:notation}

Table~\ref{tab:notation} summarizes the notation used in the main text.

\begingroup
\small
\setlength{\tabcolsep}{4pt}
\renewcommand{\arraystretch}{1.08}
\begin{longtable}{@{}>{\raggedright\arraybackslash}p{0.30\linewidth}>{\raggedright\arraybackslash}p{\dimexpr0.70\linewidth-2\tabcolsep\relax}@{}}
\caption{Notation used in the main text.}\label{tab:notation}\\
\toprule \textbf{Symbol} & \textbf{Explanation} \\ \midrule
\endfirsthead
\toprule \textbf{Symbol} & \textbf{Explanation} \\ \midrule
\endhead
\bottomrule
\endfoot
$\mathcal{D}$ & Task distribution. \\
$\mathcal{D}_{\mathrm{train}},\mathcal{D}_{\mathrm{cal}}$ & Training dataset and calibration subset. \\
$x,y$ & Task question and reference answer. \\
$\mathcal{A},N$ & Agent set and count; $i,j$ index agents. \\
$\mathcal{C},C$ & Role set and number of roles. \\
$\rho(i)$ & Role assigned to agent $i$. \\
$\mathcal{W},\mathcal{E}$ & Workflow graph and directed dependency edges. \\
$\Theta,\theta_m,M$ & Trainable parameter collection, block $m$, and block count. \\
$\phi(i)$ & Parameter-block index assigned to agent $i$. \\
$\pi_{\theta_{\phi(i)}}$ & Current policy of agent $i$. \\
$\pi_{\theta^{\mathrm{old}}_{\phi(i)}}$ & Old policy used to sample responses from agent $i$. \\
$\tau,\tau_g$ & Workflow trajectory and the $g$th sampled trajectory. \\
$t,T$ & Invocation index and number of invocations in a trajectory. \\
$i_t,h_t,y_t$ & Invoked agent, local context, and generated response. \\
$G,g$ & Number of workflow rollouts per problem and rollout index. \\
$\mathcal{R}(\tau),\mathcal{R}_g$ & Workflow outcome reward and reward of trajectory $g$. \\
$a,h$ & Generated token and token-level conditioning context. \\
$\widehat{A}_g,\widehat{A}$ & Normalized trajectory advantage and token-surrogate advantage. \\
$\mu_{\mathcal{R}},\sigma_{\mathcal{R}}$ & Group reward mean and standard deviation. \\
$\delta$ & Numerical stabilizer for advantage normalization. \\
$\omega_{\Theta}(a\mid h,i)$ & Current-to-old token probability ratio. \\
$\mathcal{J}(\Theta),\mathcal{J}_i$ & GRPO objective and agent $i$'s fixed-trajectory terms. \\
$\mathbb{E}_{\mathrm{old}}$ & Expectation over tasks and old-policy workflow rollouts. \\
$\epsilon_{\mathrm{low}},\epsilon_{\mathrm{high}}$ & Lower and upper policy-ratio clipping offsets. \\
$\ell,d_{\mathrm{in}},d_{\mathrm{out}}$ & Layer index, input dimension, and output dimension. \\
$\mathbf{W}_0,\mathbf{W}_0^{(\ell)}$ & Frozen pretrained parameters and layer $\ell$'s weight matrix. \\
$\mathbf{W}^{(\ell)},\mathbf{W}_i$ & Adapted layer weight and agent $i$'s effective layer weight. \\
$r,\gamma$ & Adaptation rank and adapter scaling coefficient. \\
$\mathbf{A},\mathbf{B}$ & Input/output low-rank factors, frozen and shared in \method{}. \\
$\mathbf{U}_r,\mathbf{V}_r,\mathbf{\Sigma}_r$ & Leading SVD left/right singular vectors and singular-value matrix. \\
$\mathbf{R},\mathbf{R}_i$ & Trainable core matrix and agent $i$'s private core. \\
$\mathbf{R}_0,\mathbf{R}_i^{(0)}$ & Common layer-specific initial core and agent $i$'s initial core. \\
$\mathcal{L}_{\mathrm{cal}}$ & Calibration cross-entropy loss on reference-answer tokens. \\
$\mathcal{T}_y,k$ & Scored answer-token positions and token index. \\
$y_k,y_{<k}$ & Reference-answer token $k$ and its preceding tokens. \\
$p_{\mathbf{W}_0}$ & Conditional token probability under the pretrained model. \\
$\widehat{\mathbf{G}}_{\mathrm{cal}}$ & Accumulated calibration gradient. \\
$\widehat{\Delta\mathbf{W}}_{\mathrm{cal}}$ & Estimated task-specific calibration update. \\
$\eta,\eta_R$ & Calibration step size and core optimization learning rate. \\
$P$ & Trainable parameters per adapted layer. \\
$P_{\mathrm{workflow}},P_{\mathrm{role}}$ & Trainable parameters per layer for WS and RS. \\
$P_{\mathrm{agent}},P_{\method{}}$ & Trainable parameters per layer for AS and \method{}. \\
$\chi^2$, PPL & Policy-mismatch diagnostic and mean response perplexity. \\
$\operatorname{sign},\operatorname{clip}$ & Element-wise sign and clipping operators. \\
$\nabla,\partial,(\cdot)^\top,|\cdot|$ & Gradient, partial derivative, transpose, and set cardinality. \\
\end{longtable}
\endgroup

\subsection{ASPECT Training Procedure}
\label{app:training-procedure}

Algorithm~\ref{alg:aspect-training} summarizes task-aligned subspace calibration and agent-specific core tuning. We use $\mathbf{W}_0$ for the complete pretrained backbone and $\mathbf{W}_0^{(\ell)}$ for the weight matrix of an adapted layer $\ell$. Calibration constructs layer-specific bases shared by all agents and a common core initialization. During reinforcement learning, the backbone and bases remain frozen, while each agent updates only its private cores.

\begin{algorithm}[h]
    \caption{Training \method{}}\label{alg:aspect-training}
    \begin{algorithmic}[1]
    \Require Pretrained backbone $\mathbf{W}_0$; workflow $\mathcal{W}$ with agents $\mathcal{A}$; training split $\mathcal{D}_{\mathrm{train}}$; rank $r$; calibration step size $\eta$
    \State Select the first 50 examples of the fixed training split as $\mathcal{D}_{\mathrm{cal}}$
    \ForAll{adapted linear layers $\ell$}
        \State $\widehat{\mathbf{G}}_{\mathrm{cal}}^{(\ell)}\gets\sum_{(x,y)\in\mathcal{D}_{\mathrm{cal}}}\nabla_{\mathbf{W}_0^{(\ell)}}\mathcal{L}_{\mathrm{cal}}(x,y;\mathbf{W}_0)$
        \State $\widehat{\Delta\mathbf{W}}_{\mathrm{cal}}^{(\ell)}\gets-\eta\,\operatorname{sign}(\widehat{\mathbf{G}}_{\mathrm{cal}}^{(\ell)})$
        \State $(\mathbf{U}_r,\mathbf{\Sigma}_r,\mathbf{V}_r)\gets\operatorname{SVD}_r(\widehat{\Delta\mathbf{W}}_{\mathrm{cal}}^{(\ell)})$
        \State $\mathbf{B}^{(\ell)}\gets\mathbf{U}_r$; $\mathbf{A}^{(\ell)}\gets\mathbf{V}_r^\top$
        \State $\mathbf{R}_0^{(\ell)}\gets\mathbf{\Sigma}_r$; $\mathbf{R}_i^{(\ell)}\gets\operatorname{copy}(\mathbf{R}_0^{(\ell)})$ for every $i\in\mathcal{A}$
    \EndFor
    \State Freeze $\mathbf{W}_0$ and all shared bases $\{\mathbf{A}^{(\ell)},\mathbf{B}^{(\ell)}\}$
    \For{$step=1,\ldots,200$}
        \State Synchronize the current agent-specific adaptation parameters with the rollout engines
        \State Sample 64 problems and $G=8$ workflow trajectories per problem, using $\phi(i)=i$
        \State Assign each trajectory's outcome reward $\mathcal{R}(\tau)$ to its trainable responses
        \State Compute advantages within aligned response groups
        \ForAll{agents $i$ with collected responses}
            \State Form agent $i$'s response batch and activate its private cores $\{\mathbf{R}_i^{(\ell)}\}$
            \State Optimize only these cores with AdamW for one epoch over the sampled responses using the masked, dual-clipped GRPO loss.
        \EndFor
        \State Update the learning rate
        \If{$step\bmod10=0$} \State Save a checkpoint \EndIf
    \EndFor
    \State \Return Private cores $\{\mathbf{R}_i^{(\ell)}\}$ and shared frozen bases $\{\mathbf{A}^{(\ell)},\mathbf{B}^{(\ell)}\}$
\end{algorithmic}
\end{algorithm}

Calibration uses the answer-token cross-entropy in~\eqref{eq:calibration-loss}, with sequences truncated to at most 512 tokens. Gradients are accumulated across calibration examples without updating the pretrained backbone. The sign-based update approximates the first AdamW update, omitting the optimizer's numerical stabilizer and decoupled weight decay.

\subsection{GRPO Implementation Details}
\label{app:grpo-implementation}

Under the trajectory-level formulation in~\eqref{eq:grpo-advantage}, each sampled workflow trajectory receives an outcome reward $\mathcal R(\tau)$. For each problem, advantages are computed by normalizing these rewards within the group of sampled workflow trajectories, using the group mean and sample standard deviation with a numerical stabilizer $\delta = 10^{-6}$. All responses used for training within the same trajectory share the resulting normalized advantage.~\eqref{eq:grpo-objective} presents the basic clipped surrogate. Let $f_{\mathrm{clip}}=\min(\omega_{\Theta}\widehat{A},\operatorname{clip}(\omega_{\Theta},1-\epsilon_{\mathrm{low}},1+\epsilon_{\mathrm{high}})\widehat{A})$ denote its token-level term, where $\omega_{\Theta}$ is the probability ratio in~\eqref{eq:grpo-ratio}. The implementation applies dual clipping to negative-advantage tokens:

\begin{equation}
    f_{\mathrm{dual}}=\begin{cases}\max(f_{\mathrm{clip}},c\widehat{A}), & \widehat{A}<0,\\ f_{\mathrm{clip}}, & \widehat{A}\geq0,\end{cases}\qquad c=3.
    \label{eq:dual-clipped-surrogate}
\end{equation}

The training loss is the negative surrogate averaged over valid generated tokens within each response and then over responses in the update batch. Padding tokens are masked out. For numerical stability, the log probability ratio is limited to $[-20,20]$ before exponentiation. No explicit reference-policy KL penalty or entropy bonus is added.

\vspace{-6pt}
\section{Additional Experimental Results}
\label{app:additional-results}

\vspace{-4pt}
\subsection{Complete Training and Validation Curves}
\label{app:complete-curves}
\vspace{-2pt}

\begin{figure}[p]
    \centering
    \vspace{-15pt}
    \includegraphics[width=\linewidth]{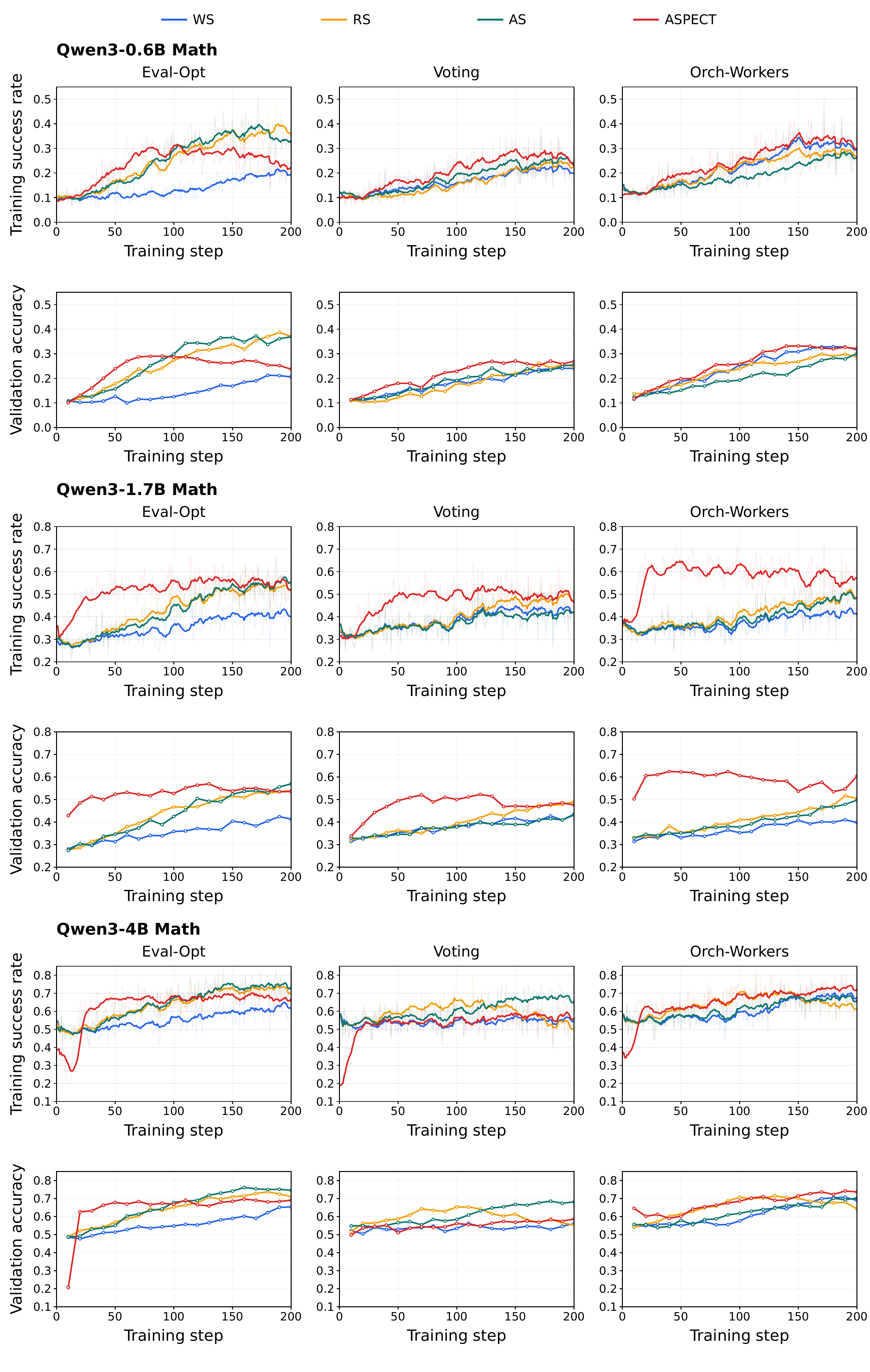}
    \vspace{-25pt}
    \caption{Training and validation curves on Math across model scales and workflows. Columns correspond to workflows. For each model, the upper row shows training success rate and the lower row shows validation accuracy.}
    \label{fig:math-main-results}
\end{figure}

\begin{figure}[p]
    \centering
    \vspace{-15pt}
    \includegraphics[width=\linewidth]{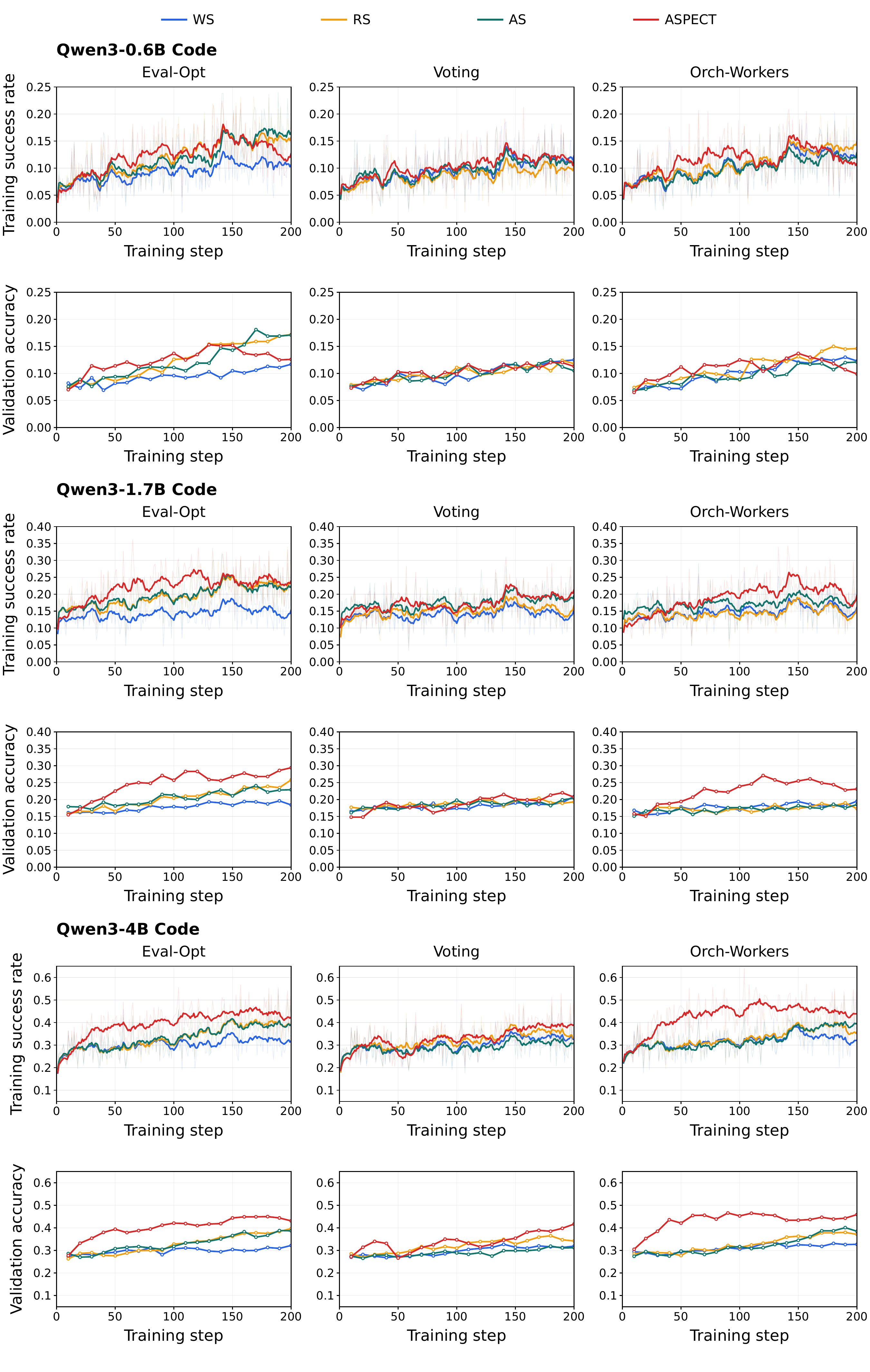}
    \vspace{-25pt}
    \caption{Training and validation curves on Code across model scales and workflows. Columns correspond to workflows. For each model, the upper row shows training success rate and the lower row shows validation accuracy.}
    \label{fig:code-main-results}
\end{figure}

Figures~\ref{fig:math-main-results} and~\ref{fig:code-main-results} present the training success rate and validation accuracy curves of WS, RS, AS, and \method{} on Math and Code, respectively, across all three model scales and workflows. These curves cover 200 training steps and complement the peak validation results in Table~\ref{tab:main-results} by showing the learning dynamics of each method. Overall, \method{} achieves higher validation accuracy and exhibits faster empirical convergence in most configurations. To assess whether the comparison depends on peak checkpoint selection, Table~\ref{tab:validation-checkpoint-summary} reports peak validation accuracy, accuracy at step 200, and mean accuracy over the last five checkpoints. We compute each metric within each configuration and then average equally across all 18 configurations. \method{} achieves the highest mean validation accuracy under all three reporting rules, outperforming WS, RS, and AS.

\vspace{-4pt}
\subsection{Hyperparameter Analysis}
\label{sec:hyperparameter-analysis}
\vspace{-2pt}

\begin{figure}[h]
    \centering
    \includegraphics[width=\linewidth]{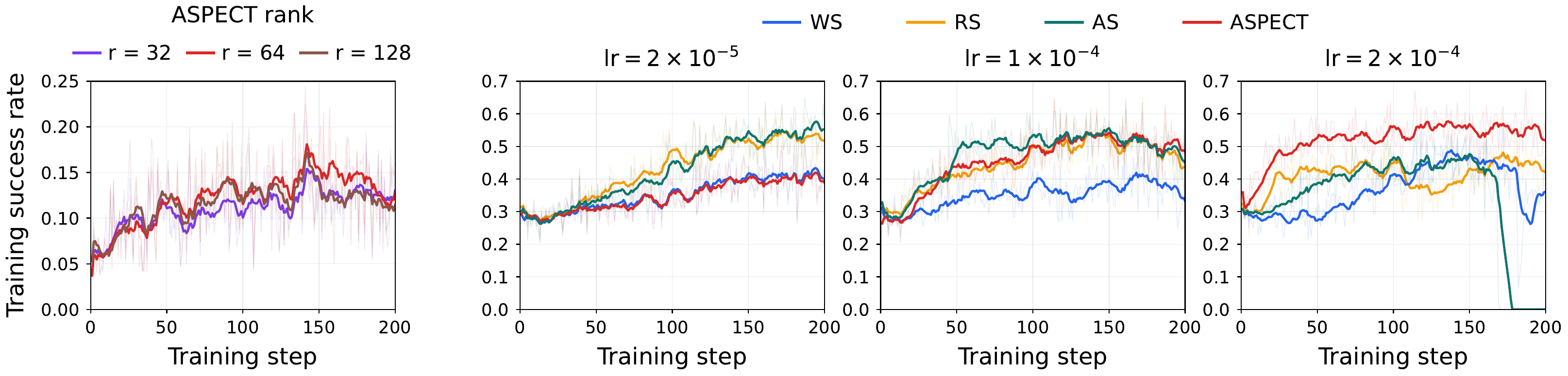}
    \vspace{-18pt}
    \caption{Hyperparameter analysis. \textbf{Left:} ASPECT with different ranks on Qwen3-0.6B Code under Eval-Opt. \textbf{Right:} Learning-rate comparisons on Qwen3-1.7B Math under Eval-Opt.}
    \label{fig:hyperparameter-analysis}
    \vspace{-5pt}
\end{figure}

Figure~\ref{fig:hyperparameter-analysis} compares ranks $r\in\{32,64,128\}$ on Qwen3-0.6B Code and learning rates $lr\in\{2\times10^{-5},1\times10^{-4},2\times10^{-4}\}$ on Qwen3-1.7B Math, both under Eval-Opt. Among the evaluated ranks, $r=64$ achieves the best training performance and is therefore selected for the main experiments, balancing performance and parameter efficiency. RS and WS train most stably at $2\times10^{-5}$, whereas \method{} improves faster during early training at higher learning rates. In the main experiments, we use $2\times10^{-5}$ for WS, RS, and AS, while \method{} uses $1\times10^{-4}$ or $2\times10^{-4}$, with detailed configurations in Appendix~\ref{hyperparameter}. Notably, LoRA-XS and LoRA-SB also use larger learning rates than standard LoRA~\citep{balazy2025loraxs,ponkshe2024initialization}, motivating method-specific tuning to account for differences in optimization variables, gradient scales, and effective weight updates. We select method-specific hyperparameters based on the observed training performance and stability.

\vspace{-4pt}
\subsection{Performance Across Workflows}
\label{app:workflow-performance}
\vspace{-2pt}

\begin{figure}[h]
    \centering
    \includegraphics[width=\linewidth]{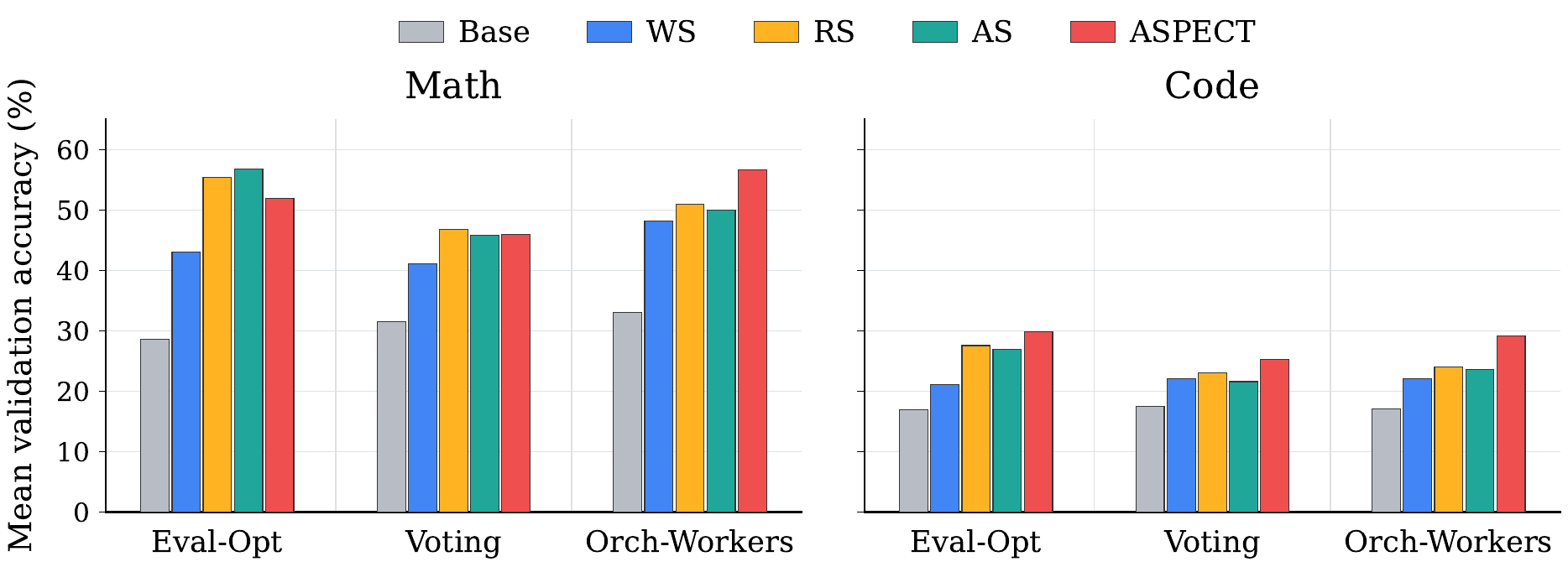}
    \vspace{-18pt}
    \caption{Workflow-level validation accuracy on Math and Code averaged across all model scales.}
    \label{fig:workflow-performance}
    \vspace{-5pt}
\end{figure}

Figure~\ref{fig:workflow-performance} compares workflow-level performance by averaging validation accuracy across Qwen3-0.6B, Qwen3-1.7B, and Qwen3-4B. Base represents the untrained backbone, while trained methods report peak validation accuracy. Within each task, Eval-Opt and Orch-Workers generally achieve higher performance than Voting. All training methods substantially improve upon Base across every task--workflow combination, demonstrating the benefits of post-training for multi-agent workflows.

\vspace{-4pt}
\subsection{Comparison with Full Fine-Tuning}
\label{app:full-ft-comparison}
\vspace{-2pt}

\begin{figure}[!ht]
    \centering
    \includegraphics[width=\linewidth]{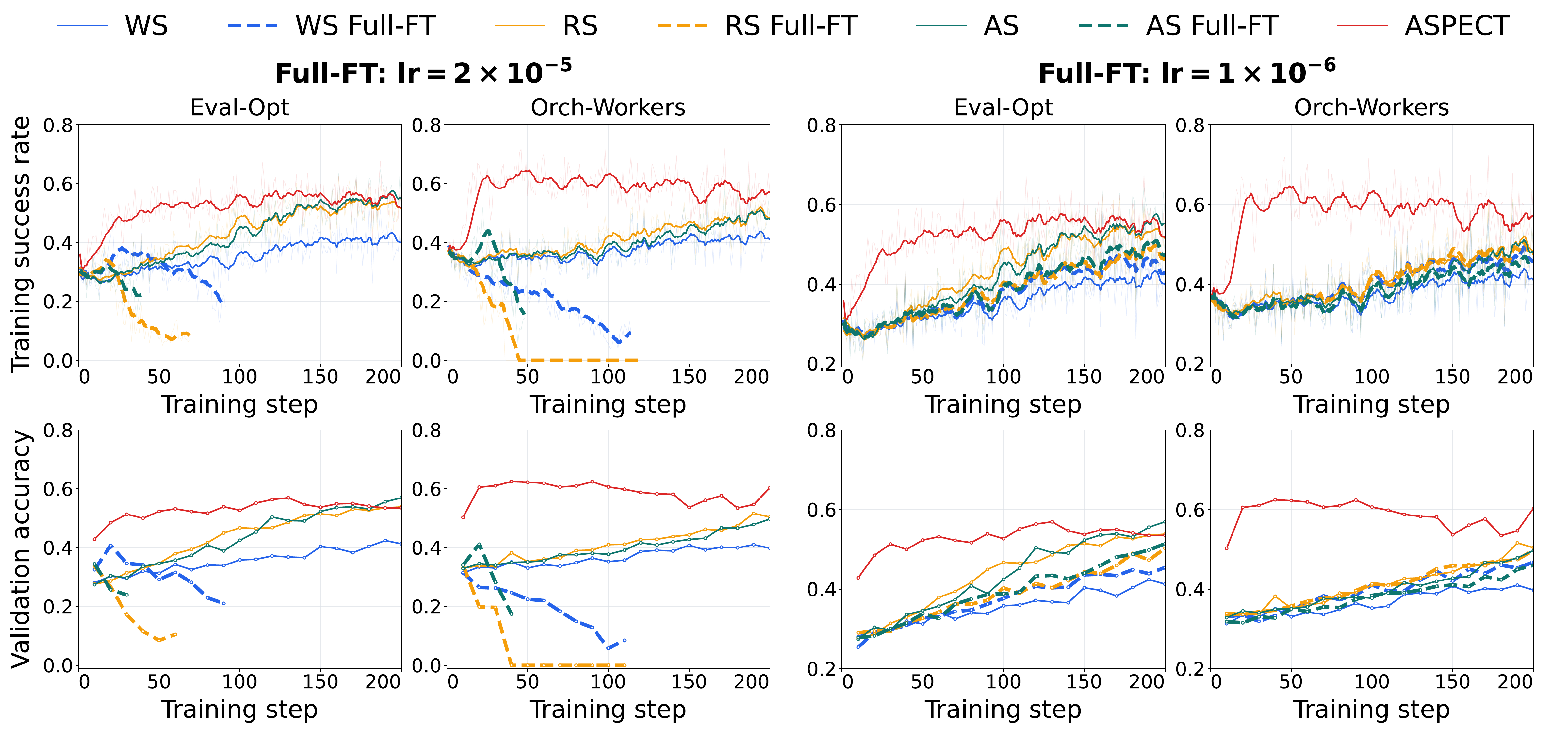}
    \vspace{-18pt}
    \caption{Full fine-tuning comparisons on Qwen3-1.7B Math under Eval-Opt and Orch-Workers. \textbf{Left:} Full-FT with learning rate $2\times10^{-5}$. \textbf{Right:} Full-FT with learning rate $10^{-6}$. Rows show training success rate and validation accuracy.}
    \label{fig:full-ft-comparison}
    \vspace{-5pt}
\end{figure}

We compare \method{} with Full Fine-Tuning (Full-FT) on Qwen3-1.7B Math under Eval-Opt and Orch-Workers. WS Full-FT trains one model shared across agents, RS Full-FT trains one model per role, and AS Full-FT trains an independent model per agent. Table~\ref{tab:full_ft_parameters} reports trainable parameter counts, while Table~\ref{tab:full_ft_performance} summarizes peak validation accuracy within 200 training steps. At the LoRA baseline learning rate of $2\times10^{-5}$, Full-FT exhibits substantial early performance degradation (Figure~\ref{fig:full-ft-comparison}, left). Prior work reports that optimal LoRA learning rates can be approximately an order of magnitude larger than those for Full-FT~\citep{schulman2025lora}. We therefore adopt $10^{-6}$, consistent with the default learning rate in the UnityMAS-O implementation~\citep{chen2026unitymas}. The right panels show improved stability, but Full-FT does not consistently outperform its LoRA counterparts over the observed training interval. These results highlight the importance of method-specific learning-rate selection, while Full-FT incurs substantially greater parameter and memory costs~\citep{chen2026learningrate}. Prior work suggests that task-specific adaptation can have low intrinsic rank, allowing compact low-rank updates to amplify task-relevant features already present in pretrained weights~\citep{hu2022lora}. This provides a plausible explanation for why parameter-efficient adaptation can match Full-FT on particular downstream tasks without updating the entire backbone. In comparison, \method{} achieves faster improvements and stronger performance with substantially fewer trainable parameters. These findings suggest that, for specialized tasks, RL can achieve better performance with compact trainable parameterizations rather than the larger parameter sets used by Full-FT or standard LoRA.

\begin{table}[H]
    \centering
    \vspace{-25pt}
    \small
    \caption{Mean validation accuracy (\%) across all 18 configurations under three checkpoint reporting rules. The last five checkpoints are at steps 160-200. Bold marks the best result in each row.}
    \vspace{3pt}
    \label{tab:validation-checkpoint-summary}
    \begin{tabular}{lcccc}
        \toprule
        \textbf{Reporting rule} & \textbf{WS} & \textbf{RS} & \textbf{AS} & \textbf{\method{}} \\
        \midrule
        Peak accuracy                       & 32.94 & 37.98 & 37.48 & \textbf{39.80} \\
        Step-200 accuracy                   & 32.40 & 36.21 & 36.98 & \textbf{37.96} \\
        Mean over the last five checkpoints & 31.75 & 36.07 & 36.01 & \textbf{37.78} \\
        \bottomrule
    \end{tabular}
\end{table}

\begin{table}[H]
    \centering
    \vspace{-10pt}
    \caption{Trainable parameters (M) for Qwen3-1.7B on Math. Full-FT counts all trainable parameters of each independent model, including the entire backbone.}
    \vspace{3pt}
    \label{tab:full_ft_parameters}
    \resizebox{\textwidth}{!}{%
    \begin{tabular}{@{}llccccccc@{}}
    \toprule
    \multirow[c]{2}{*}[-2pt]{\textbf{Model}}
    & \multirow[c]{2}{*}[-2pt]{\textbf{Workflow}}
    & \multicolumn{3}{c}{\textbf{LoRA-FT}}
    & \multicolumn{3}{c}{\textbf{Full-FT}}
    & \multirow[c]{2}{*}[-2pt]{\textbf{ASPECT}} \\
    \cmidrule(lr){3-5}\cmidrule(lr){6-8}
    & & WS & RS & AS & WS & RS & AS & \\
    \midrule
    \multirow[c]{2}{*}{Qwen3-1.7B}
    & Eval-Opt & 69.73 & 139.46 & 139.46 & 1720.57 & 3441.15 & 3441.15 & \textbf{1.61} \\
    & Orch-Workers & 69.73 & 209.19 & 348.65 & 1720.57 & 5161.72 & 8602.87 & \textbf{4.01} \\
    \bottomrule
    \end{tabular}
    \vspace{-5pt}
    }
\end{table}

\begin{table}[H]
    \centering
    \vspace{-20pt}
    \caption{Peak validation accuracy (\%) within the first 200 training steps on Qwen3-1.7B Math. Full-FT uses a learning rate of $1\times10^{-6}$.}
    \vspace{3pt}
    \label{tab:full_ft_performance}
    \resizebox{\textwidth}{!}{%
    \begin{tabular}{@{}lllcccccccc@{}}
    \toprule
    \multirow[c]{2}{*}[-2pt]{\textbf{Task}}
    & \multirow[c]{2}{*}[-2pt]{\textbf{Model}}
    & \multirow[c]{2}{*}[-2pt]{\textbf{Workflow}}
    & \multirow[c]{2}{*}[-2pt]{\textbf{Base}}
    & \multicolumn{3}{c}{\textbf{LoRA-FT}}
    & \multicolumn{3}{c}{\textbf{Full-FT}}
    & \multirow[c]{2}{*}[-2pt]{\textbf{ASPECT}} \\
    \cmidrule(lr){5-7}\cmidrule(lr){8-10}
    & & & & WS & RS & AS & WS & RS & AS & \\
    \midrule
    \multirow[c]{2}{*}{Math}
    & \multirow[c]{2}{*}{Qwen3-1.7B}
    & Eval-Opt & 26.70 & 42.42 & 53.82 & \textbf{56.94} & 45.47 & 50.28 & 51.42 & \textbf{56.94} \\
    & & Orch-Workers & 32.15 & 41.01 & 51.63 & 49.72 & 46.81 & 49.79 & 46.03 & \textbf{62.46} \\
    \bottomrule
    \end{tabular}
    \vspace{-5pt}
    }
\end{table}

\subsection{Additional Learning Rate Sensitivity}
\label{sec:matched-learning-rate}
\begin{figure}[h]
    \centering
    \vspace{-13pt}
    \includegraphics[width=0.7\linewidth]{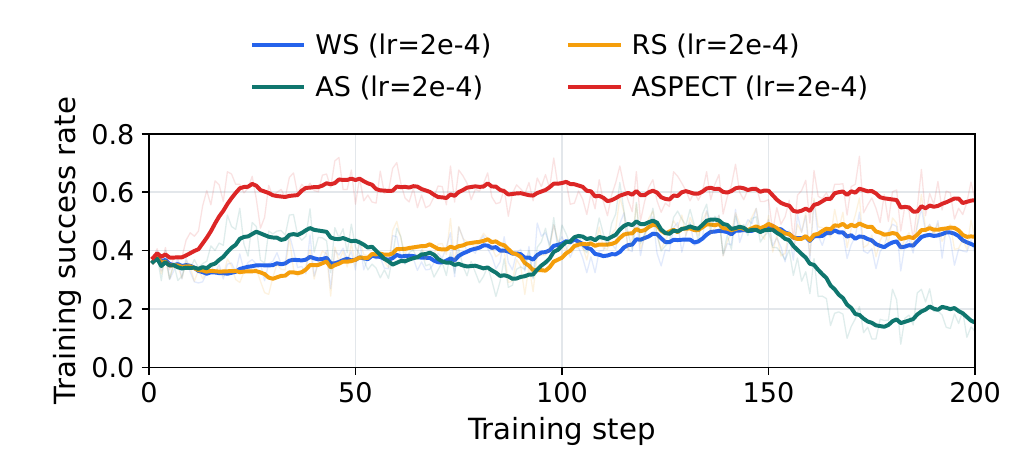}
    \begingroup
    \vspace{-13pt}
    \caption{Training success rates on Qwen3-1.7B Math under Orch-Workers with the same learning rate of \(2\times10^{-4}\) for all methods.}
    \label{fig:matched-learning-rate}
    \endgroup
    \vspace{-5pt}
\end{figure}

To further test whether the baselines' slower learning is due to their lower learning rate, we increased the learning rate of WS, RS, and AS from \(2\times10^{-5}\) to \(2\times10^{-4}\), matching \method{} on Qwen3-1.7B Math under Orch-Workers. Figure~\ref{fig:matched-learning-rate} shows that WS and RS still improve slowly, while AS exhibits larger fluctuations in training success. These observations are consistent with the learning-rate sensitivity reported in Section~\ref{sec:hyperparameter-analysis}.\par

\subsection{Multi-Seed Results}
\label{sec:multi-seed-results}
\begin{figure}[h]
    \centering
    \includegraphics[width=\linewidth]{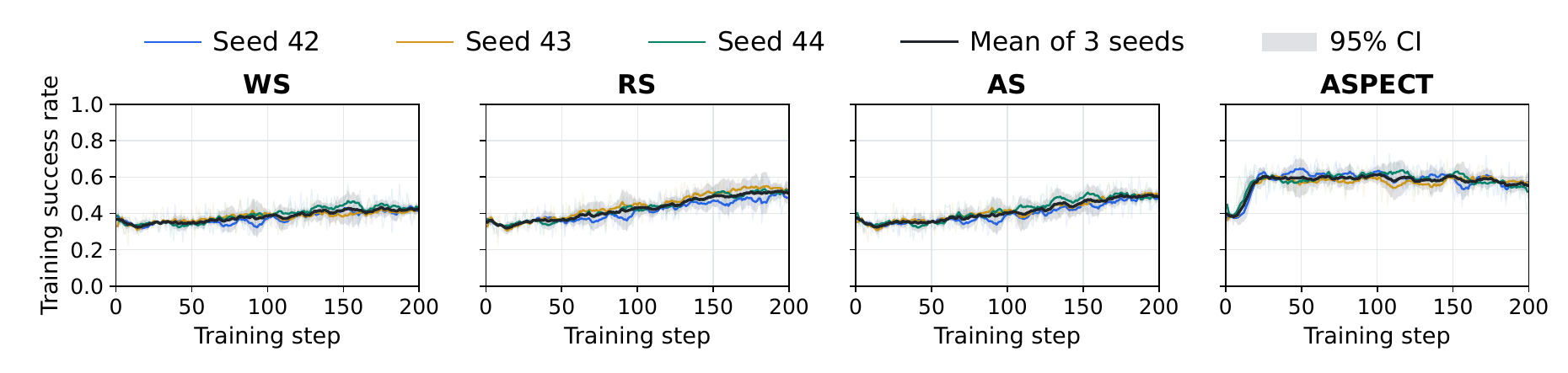}
    \begingroup
    \vspace{-15pt}
    \caption{Training success rates of WS, RS, AS, and \method{} across three seeds (42, 43, and 44) on Qwen3-1.7B Math under Orch-Workers. Black curves show the mean across seeds, and shaded bands indicate pointwise 95\% confidence intervals (CI).}
    \label{fig:multi-seed}
    \endgroup
    \vspace{-7pt}
\end{figure}

Training multi-agent LLM workflows is computationally expensive and time-consuming, so the main results report one seed per configuration. To assess sensitivity to the random seed, we selected Qwen3-1.7B Math under Orch-Workers and ran WS, RS, AS, and \method{} with three seeds each (42, 43, and 44). As shown in Figure~\ref{fig:multi-seed}, the training curves for each method follow similar trajectories across seeds. Table~\ref{tab:multi-seed-results} further shows that \method{} achieves the highest peak validation accuracy at every seed, with a mean of 61.36\% and a sample standard deviation of 1.26 percentage points. These results show that \method{}'s performance advantage in this setting persists across independent runs with different random seeds.\par

\begin{table}[h]
    \centering
    \vspace{-5pt}
    \begingroup
    \caption{Peak validation accuracy (\%) within 200 training steps across three seeds on Qwen3-1.7B Math under Orch-Workers. SD denotes the sample standard deviation across seeds. Bold indicates the highest peak accuracy for each seed and the highest mean.}
    \vspace{5pt}
    \label{tab:multi-seed-results}
    \small
    \setlength{\tabcolsep}{10pt}
    \renewcommand{\arraystretch}{1.15}
    \begin{tabular}{@{}ccccc@{}}
        \toprule
        \textbf{Method} & \textbf{Seed 42} & \textbf{Seed 43} & \textbf{Seed 44} & \textbf{Peak mean $\pm$ SD} \\
        \midrule
        WS        & 41.01 & 41.01 & 46.25 & $42.75 \pm 3.03$ \\
        RS        & 51.63 & 54.96 & 53.19 & $53.26 \pm 1.67$ \\
        AS        & 49.72 & 51.56 & 51.42 & $50.90 \pm 1.02$ \\
        \method{} & \textbf{62.46} & \textbf{59.99} & \textbf{61.61} & $\mathbf{61.36 \pm 1.26}$ \\
        \bottomrule
    \end{tabular}
    \endgroup
\end{table}

\subsection{Sample Efficiency Analysis}
\label{sec:sample-efficiency}

To assess sample efficiency, we compare the mean validation accuracy of WS, RS, AS, and \method{} across all 18 configurations at training steps 100 and 200. As shown in Table~\ref{tab:sample-efficiency}, \method{} achieves the highest mean validation accuracy at both checkpoints. At step 100, its accuracy reaches 36.57\%, compared with 28.07\%, 32.32\%, and 30.88\% for WS, RS, and AS, respectively. Moreover, \method{} reaches 96.34\% of its step-200 mean accuracy using only half the training updates, the highest proportion among the four methods. Together with the learning curves in Figures~\ref{fig:math-main-results} and~\ref{fig:code-main-results}, these results support \method{}'s faster empirical convergence and higher sample efficiency in the evaluated settings.\par

\begin{table}[h!]
    \centering
    \vspace{-10pt}
    \begingroup
    \caption{Mean validation accuracy (\%) across all 18 configurations at steps 100 and 200. The final column reports the ratio of the two means, expressed as a percentage. Bold indicates the highest value in each column.}
    \vspace{5pt}
    \label{tab:sample-efficiency}
    \small
    \setlength{\tabcolsep}{12pt}
    \renewcommand{\arraystretch}{1.15}
    \begin{tabular}{@{}cccc@{}}
        \toprule
        \textbf{Method} & \textbf{Step 100} & \textbf{Step 200} & \textbf{Step 100 / Step 200} \\
        \midrule
        WS        & 28.07 & 32.40 & 86.65\% \\
        RS        & 32.32 & 36.21 & 89.25\% \\
        AS        & 30.88 & 36.98 & 83.51\% \\
        \method{} & \textbf{36.57} & \textbf{37.96} & \textbf{96.34\%} \\
        \bottomrule
    \end{tabular}
    \endgroup
\end{table}

\vspace{-2pt}
\section{Experimental Hyperparameter Configuration}
\label{hyperparameter}
\vspace{-2pt}

We compare \method{} with three baselines: workflow-level sharing (WS), role-level sharing (RS), and agent-level separation (AS). WS uses one LoRA adapter for the entire workflow, RS assigns one adapter to each role, and AS assigns an independent adapter to every agent instance. Their parameter mappings are $\phi_{\mathrm{WS}}(i)=1$, $\phi_{\mathrm{RS}}(i)=\rho(i)$, and $\phi_{\mathrm{AS}}(i)=i$, respectively. Although AS and \method{} share the same instance-level mapping, AS trains complete LoRA factors, whereas \method{} trains only private cores within shared frozen bases. All methods freeze the pretrained backbone and adapt the attention and MLP linear projections without trainable biases. Tables~\ref{tab:main-common-config} and~\ref{tab:main-adapter-config} summarize the main-experiment settings.

\begin{table}[h]
    \centering
    \small
    \caption{Common main-experiment hyperparameters. Training steps refer to workflow sampling and update iterations.}
    \vspace{5pt}
    \label{tab:main-common-config}
    \begin{tabular}{@{}p{0.49\linewidth}p{0.46\linewidth}@{}}\toprule
    \textbf{Hyperparameter} & \textbf{Value} \\ \midrule
    Training steps & 200 \\
    Problems per step / $G$ & 64 / 8 \\
    PPO minibatch size / epochs & 64 / 1 \\
    Dynamic microbatching & Enabled \\
    Nominal microbatch size per GPU & 4 \\
    Token budget per actor microbatch & 40,960 per GPU \\
    Optimizer / $(\beta_1,\beta_2)$ & AdamW / $(0.9,0.999)$ \\
    Weight decay / gradient-norm clipping & $0.01$ / $1.0$ \\
    LR schedule / warmup & Cosine / 15 \\
    $(\epsilon_{\mathrm{low}},\epsilon_{\mathrm{high}})$ & $(0.2,0.28)$ \\
    Dual-clipping coefficient $c$ & $3.0$ \\
    GRPO stabilizer $\delta$ & $10^{-6}$ \\
    Loss reduction & Token mean, then response mean \\
    Reference-policy KL penalty & Disabled \\
    Entropy coefficient & $0$ \\
    Sampling temperature & $0.7$ \\
    LoRA dropout & $0$ \\
    Thinking mode & Disabled \\
    Split / shuffle seed & 42 / 42 \\
    Checkpoint / validation interval & 10 steps \\
    \bottomrule
\end{tabular}
\end{table}
    
\begin{table}[h]
    \centering
    \small
    \caption{Method-specific main-experiment settings for Math and Code. Learning rates are the configured peak values.}
    \vspace{5pt}
    \label{tab:main-adapter-config}
    \setlength{\tabcolsep}{5pt}
    \begin{tabular}{@{}lcccc@{}}\toprule
    \textbf{Hyperparameter} & \textbf{WS} & \textbf{RS} & \textbf{AS} & \textbf{\method{}} \\ \midrule
    Trainable tensors & $\mathbf{A},\mathbf{B}$ & $\mathbf{A}_{\rho(i)},\mathbf{B}_{\rho(i)}$ & $\mathbf{A}_i,\mathbf{B}_i$ & $\mathbf{R}_i$ \\
    Rank $r$ & 64 & 64 & 64 & 64 \\
    Learning rate: Qwen3-0.6B & $2\times10^{-5}$ & $2\times10^{-5}$ & $2\times10^{-5}$ & $1\times10^{-4}$ \\
    Learning rate: Qwen3-1.7B / 4B & $2\times10^{-5}$ & $2\times10^{-5}$ & $2\times10^{-5}$ & $2\times10^{-4}$ \\
    \bottomrule
\end{tabular}
\end{table}

For the main experiments, the calibration step size is $\eta=10^{-4}/15\approx6.67\times10^{-6}$ for Qwen3-0.6B and $\eta=2\times10^{-4}/15\approx1.33\times10^{-5}$ for Qwen3-1.7B and Qwen3-4B, distinct from the core optimization learning rate $\eta_R$. Calibration uses 50 training examples with a maximum sequence length of 512 tokens, followed by randomized rank-$r$ SVD with 10 subspace iterations and seed 42. Dataset splitting and training-data shuffling also use seed 42. The \method{} (w/o TSC) variant constructs frozen bases from pretrained weights and initializes core entries from a zero-mean Gaussian distribution with standard deviation $10^{-5}$, using layer-specific seeds derived from seed 42 and module names. Within each adapted layer, the same initial core is copied to all agents as independent trainable parameters.

The main experiments use rank $r=64$ for all methods. Each training step samples 64 problems and eight workflow trajectories per problem. We use cosine learning-rate scheduling with warmup and method-specific learning rates listed in Table~\ref{tab:main-adapter-config}.
We use the three workflows defined in Section~\ref{sec:multi-agent-workflows}. Eval-Opt permits at most three refinement iterations for Math and two for Code. Voting uses three same-role generators and one aggregator. Orch-Workers uses an orchestrator, three available same-role worker instances, and a synthesizer; three workers are invoked according to the generated plan. Math input/response token limits are 30,720/5,120 for Eval-Opt and 20,480/5,120 for Voting and Orch-Workers. Code limits are 10,240/2,048 for Qwen3-0.6B and Qwen3-1.7B, and 20,480/5,120 for Qwen3-4B.
DAPO-Math contains 12,704 training and 1,412 validation problems, while DeepCoder contains 13,995 training and 1,000 validation problems. All methods use the same splits. Math outputs are checked against reference answers using the task verifier; Code solutions must pass all retained hidden tests.

\section{Implementation and Computational Resources}
\label{app:implementation}

\noindent\textbf{Experimental Coverage.}
The main experiments comprise 72 configurations spanning three model scales (Qwen3-0.6B, Qwen3-1.7B, and Qwen3-4B), two tasks (Math and Code), three workflows (Eval-Opt, Voting, and Orch-Workers), and four methods (WS, RS, AS, and ASPECT). Each configuration runs for 200 training steps with validation on the complete split every 10 steps, yielding 20 evaluation points per configuration and 1,440 in total.

\noindent\textbf{Hardware.}
The experiments were primarily executed on computing nodes equipped with NVIDIA L20X GPUs (140.4 GiB VRAM per GPU) and Intel(R) Xeon(R) Platinum 8558 processors, with four GPUs allocated to each experimental configuration.

\noindent\textbf{Software.}
We use Python 3.10.16, PyTorch 2.7.1 with CUDA 12.6, Transformers 4.57.0, and PEFT 0.19.1, with vLLM 0.10.0 for rollout generation and Ray 2.55.1 for distributed execution.

\noindent\textbf{Computational Cost.}
The main experimental campaign consumed approximately 12,846 GPU-hours, measured as aggregate GPU time rather than elapsed wall-clock time. It is estimated that one configuration requires approximately 44 hours to complete 200 training steps. Rollout generation, workflow execution, and weight synchronization account for approximately 51\% of the runtime, parameter updates for 35\%, old-policy log-probability computation for 12\%, and advantage computation, checkpoint saving, and other overhead for the remaining 2\%.

\noindent\textbf{Task-Aligned Subspace Calibration.}
ASPECT performs a one-time calibration stage using 50 examples with a maximum sequence length of 512 tokens. The recorded calibration computation time averaged 5.08 seconds per initialization (range: 4.00--7.09 seconds) using eight GPUs. This measurement includes gradient estimation, aggregation, and rank-64 randomized SVD, but excludes model loading, initial buffer allocation, and final artifact publication. The resulting subspace basis is cached and reused across compatible configurations.

\section{Theoretical Properties of ASPECT}
\label{app:theoretical-analysis}

We establish three properties of \method{}, extending the fixed-basis analysis of LoRA-SB~\citep{ponkshe2024initialization} to multi-agent optimization. These results characterize the parameterization rather than guarantee convergence or superior performance.

\paragraph{Setup.}
Consider one adapted layer per agent, holding all other layers fixed. The results extend blockwise to multiple adapted layers. Let $N=|\mathcal A|$, $m=d_{\mathrm{out}}$, $n=d_{\mathrm{in}}$, and $\gamma>0$. The frozen bases satisfy $\mathbf B^\top\mathbf B=\mathbf A\mathbf A^\top=\mathbf I_r$, with $\mathbf B\in\mathbb R^{m\times r}$ and $\mathbf A\in\mathbb R^{r\times n}$. Define
\begin{equation}
    \Phi_i(\mathbf R_i)=\mathbf W_0+\gamma\mathbf B\mathbf R_i\mathbf A,
    \qquad
    \mathcal S=\{\mathbf B\mathbf Z\mathbf A:\mathbf Z\in\mathbb R^{r\times r}\}.
    \label{eq:theory-parameterization}
\end{equation}
Write $\boldsymbol R=(\mathbf R_i)_{i\in\mathcal A}$, $\boldsymbol W=(\mathbf W_i)_{i\in\mathcal A}$, and $\Phi(\boldsymbol R)=(\Phi_i(\mathbf R_i))_{i\in\mathcal A}$. Given its context, each agent's policy depends only on its own effective weights. The workflow and reward function are otherwise unchanged.

\begin{aspectprop}[Objective preservation within the shared subspace]
\label{prop:aspect-objective}
Let $F(\boldsymbol W)=\mathbb E_{x\sim\mathcal D,\,\tau\sim p_{\boldsymbol W}(\cdot\mid x)}[\mathcal R(\tau)]$ be the expected workflow reward, assumed finite. Under the ASPECT parameterization, the expected workflow reward is $F_R=F\circ\Phi$, and
\begin{equation}
    \sup_{\boldsymbol R}F_R(\boldsymbol R)
    =\sup_{\boldsymbol W\in(\mathbf W_0+\mathcal S)^N}F(\boldsymbol W)
    \leq\sup_{\boldsymbol W\in(\mathbb R^{m\times n})^N}F(\boldsymbol W).
    \label{eq:theory-restricted-objective}
\end{equation}
The same composition identity holds for a fixed-batch GRPO surrogate when sampled contexts, old probabilities, advantages, and reduction weights are kept fixed.
\end{aspectprop}

\begin{proof}
For each agent and each fixed context, the core parameterization and its corresponding effective weights define identical conditional output probabilities. Hence the induced workflow distribution and expected reward are identical. Each $\Phi_i$ maps bijectively onto $\mathbf W_0+\mathcal S$, with inverse $\gamma^{-1}\mathbf B^\top(\mathbf W_i-\mathbf W_0)\mathbf A^\top$. This proves the equality of restricted suprema; set inclusion gives the inequality. For a fixed sampled batch, identical token probabilities also preserve every probability ratio and clipped surrogate term, proving the corresponding GRPO identity.
\end{proof}

Thus, ASPECT changes the feasible parameter space, not the reward or surrogate definition. This does not imply equality with the unrestricted optimal return, nor does it equate the GRPO surrogate with the expected reward.

\begin{aspectprop}[Gradient isolation for a fixed sampled batch]
\label{prop:aspect-isolation}
Fix the sampled contexts, old probabilities, advantages, and reduction weights. Let $\widehat{\mathcal J}_{i,\mathcal B}$ collect the GRPO terms generated by agent $i$ in batch $\mathcal B$, with no additional parameter-dependent cross-agent regularizer. Then
\begin{equation}
    \widehat{\mathcal J}_{R,\mathcal B}(\boldsymbol R)
    =\sum_{i\in\mathcal A}\widehat{\mathcal J}_{i,\mathcal B}(\mathbf R_i),
    \qquad
    \frac{\partial\widehat{\mathcal J}_{i,\mathcal B}}{\partial\mathbf R_j}=0
    \quad(j\neq i)
    \label{eq:theory-isolated-gradient}
\end{equation}
where the derivatives exist.
\end{aspectprop}

\begin{proof}
For a response from agent $i$, its recomputed probabilities depend only on $\Phi_i(\mathbf R_i)$ because the input context is fixed. The remaining quantities in its surrogate terms are constants. Neither ordinary clipping nor dual clipping introduces another agent's parameters. Grouping terms by their generating agent yields the decomposition and the zero cross-agent derivatives. At clipping boundaries, ordinary differentiability is not guaranteed, but the parameter dependence remains separated.
\end{proof}

This is a conditional property of the sampled surrogate. Agents remain statistically coupled through the workflow distribution and shared rewards; the expected reward need not decompose across agents. The statement does not preclude optimizer-level coupling through global gradient clipping.

\begin{aspectprop}[Core gradients and orthogonal projection]
\label{prop:aspect-projection}
For any differentiable scalar objective $H(\boldsymbol W)$, let $\mathbf G_i=\nabla_{\mathbf W_i}H$ at $\boldsymbol W=\Phi(\boldsymbol R)$. Then
\begin{equation}
    \nabla_{\mathbf R_i}(H\circ\Phi)
    =\gamma\mathbf B^\top\mathbf G_i\mathbf A^\top,
    \qquad
    \mathcal P_{\mathcal S}(\mathbf G_i)
    =\mathbf B\mathbf B^\top\mathbf G_i\mathbf A^\top\mathbf A,
    \label{eq:theory-projected-gradient}
\end{equation}
where $\mathcal P_{\mathcal S}(\mathbf G_i)$ uniquely minimizes $\|\mathbf G_i-\mathbf D\|_F^2$ over $\mathbf D\in\mathcal S$. A plain core gradient-ascent step, $\Delta\mathbf R_i=\eta_R\nabla_{\mathbf R_i}(H\circ\Phi)$, induces
\begin{equation}
    \Delta\mathbf W_i
    =\eta_R\gamma^2\mathcal P_{\mathcal S}(\mathbf G_i).
    \label{eq:theory-projected-step}
\end{equation}
\end{aspectprop}

\begin{proof}
Using the Frobenius inner product and $\mathrm d\mathbf W_i=\gamma\mathbf B(\mathrm d\mathbf R_i)\mathbf A$ gives
\begin{equation}
    \mathrm dH
    =\sum_i\langle\mathbf G_i,\gamma\mathbf B(\mathrm d\mathbf R_i)\mathbf A\rangle_F
    =\sum_i\langle\gamma\mathbf B^\top\mathbf G_i\mathbf A^\top,
                     \mathrm d\mathbf R_i\rangle_F.
    \label{eq:theory-gradient-differential}
\end{equation}
This proves the chain-rule identity. Set $\mathbf P_i=\mathbf B\mathbf B^\top\mathbf G_i\mathbf A^\top\mathbf A\in\mathcal S$. Orthonormality implies $\mathbf B^\top(\mathbf G_i-\mathbf P_i)\mathbf A^\top=0$, so the residual is orthogonal to every matrix in $\mathcal S$. Consequently, for every $\mathbf D\in\mathcal S$,
\begin{equation}
    \|\mathbf G_i-\mathbf D\|_F^2
    =\|\mathbf G_i-\mathbf P_i\|_F^2+\|\mathbf P_i-\mathbf D\|_F^2,
    \label{eq:theory-projection-residual}
\end{equation}
which shows that $\mathbf P_i$ is the unique minimizer. Finally, substituting $\Delta\mathbf R_i=\eta_R\nabla_{\mathbf R_i}(H\circ\Phi)$ into $\Delta\mathbf W_i=\gamma\mathbf B\Delta\mathbf R_i\mathbf A$ proves~\eqref{eq:theory-projected-step}.
\end{proof}

The approximation is optimal within the fixed subspace $\mathcal S$, not over all matrices of rank at most $r$.~\eqref{eq:theory-projected-step} describes an unpreconditioned gradient step, not the full AdamW update used in experiments. For any optimizer, however, $\Delta\mathbf W_i=\gamma\mathbf B\Delta\mathbf R_i\mathbf A\in\mathcal S$ remains exact. These identities explain how agents can share adaptation directions while updating disjoint coordinates, without asserting monotonic reward improvement or equivalence to unrestricted Full-FT.

\end{document}

%% file: math_commands.tex
\usepackage{amsmath,amsfonts,bm}

\def\eqref#1{equation~\ref{#1}}

\def\1{\bm{1}}

\DeclareMathAlphabet{\mathsfit}{\encodingdefault}{\sfdefault}{m}{sl}
\SetMathAlphabet{\mathsfit}{bold}{\encodingdefault}{\sfdefault}{bx}{n}



%% file: iclr2027_conference.bib
@article{tran2025multiagent,
  title={Multi-Agent Collaboration Mechanisms: A Survey of {LLM}s},
  author={Tran, Khanh-Tung and Dao, Dung and Nguyen, Minh-Duong and Pham, Quoc-Viet and O'Sullivan, Barry and Nguyen, Hoang D.},
  journal={arXiv preprint arXiv:2501.06322},
  year={2025},
  url={https://arxiv.org/abs/2501.06322}
}

@inproceedings{chen2024agentverse,
  title={{AgentVerse}: Facilitating Multi-Agent Collaboration and Exploring Emergent Behaviors},
  author={Chen, Weize and Su, Yusheng and Zuo, Jingwei and Yang, Cheng and Yuan, Chenfei and Chan, Chi-Min and Yu, Heyang and Lu, Yaxi and Hung, Yi-Hsin and Qian, Chen and Qin, Yujia and Cong, Xin and Xie, Ruobing and Liu, Zhiyuan and Sun, Maosong and Zhou, Jie},
  booktitle={The Twelfth International Conference on Learning Representations},
  year={2024},
  url={https://proceedings.iclr.cc/paper_files/paper/2024/hash/578e65cdee35d00c708d4c64bce32971-Abstract-Conference.html}
}

@inproceedings{qian2024chatdev,
  title={{ChatDev}: Communicative Agents for Software Development},
  author={Qian, Chen and Liu, Wei and Liu, Hongzhang and Chen, Nuo and Dang, Yufan and Li, Jiahao and Yang, Cheng and Chen, Weize and Su, Yusheng and Cong, Xin and Xu, Juyuan and Li, Dahai and Liu, Zhiyuan and Sun, Maosong},
  booktitle={Proceedings of the 62nd Annual Meeting of the Association for Computational Linguistics},
  pages={15174--15186},
  year={2024},
  publisher={Association for Computational Linguistics},
  doi={10.18653/v1/2024.acl-long.810},
  url={https://aclanthology.org/2024.acl-long.810/}
}

@inproceedings{hong2024metagpt,
  title={{MetaGPT}: Meta Programming for a Multi-Agent Collaborative Framework},
  author={Hong, Sirui and Zhuge, Mingchen and Chen, Jonathan and Zheng, Xiawu and Cheng, Yuheng and Wang, Jinlin and Zhang, Ceyao and Wang, Zili and Yau, Steven Ka Shing and Lin, Zijuan and Zhou, Liyang and Ran, Chenyu and Xiao, Lingfeng and Wu, Chenglin and Schmidhuber, J{\"u}rgen},
  booktitle={The Twelfth International Conference on Learning Representations},
  year={2024},
  url={https://proceedings.iclr.cc/paper_files/paper/2024/hash/6507b115562bb0a305f1958ccc87355a-Abstract-Conference.html}
}

@inproceedings{chan2024chateval,
  title={{ChatEval}: Towards Better {LLM}-Based Evaluators through Multi-Agent Debate},
  author={Chan, Chi-Min and Chen, Weize and Su, Yusheng and Yu, Jianxuan and Xue, Wei and Zhang, Shanghang and Fu, Jie and Liu, Zhiyuan},
  booktitle={The Twelfth International Conference on Learning Representations},
  year={2024},
  url={https://proceedings.iclr.cc/paper_files/paper/2024/hash/25cc3adf8c85f7c70989cb8a97a691a7-Abstract-Conference.html}
}

@inproceedings{smit2024mad,
  title={Should We Be Going {MAD}? A Look at Multi-Agent Debate Strategies for {LLM}s},
  author={Smit, Andries Petrus and Grinsztajn, Nathan and Duckworth, Paul and Barrett, Thomas D. and Pretorius, Arnu},
  booktitle={Proceedings of the 41st International Conference on Machine Learning},
  pages={45883--45905},
  volume={235},
  series={Proceedings of Machine Learning Research},
  year={2024},
  publisher={PMLR},
  url={https://proceedings.mlr.press/v235/smit24a.html}
}

@inproceedings{du2024debate,
  title={Improving Factuality and Reasoning in Language Models through Multiagent Debate},
  author={Du, Yilun and Li, Shuang and Torralba, Antonio and Tenenbaum, Joshua B. and Mordatch, Igor},
  booktitle={Proceedings of the 41st International Conference on Machine Learning},
  pages={11733--11763},
  volume={235},
  series={Proceedings of Machine Learning Research},
  year={2024},
  publisher={PMLR},
  url={https://proceedings.mlr.press/v235/du24e.html}
}

@inproceedings{chen2024reconcile,
  title={{ReConcile}: Round-Table Conference Improves Reasoning via Consensus among Diverse {LLM}s},
  author={Chen, Justin and Saha, Swarnadeep and Bansal, Mohit},
  booktitle={Proceedings of the 62nd Annual Meeting of the Association for Computational Linguistics},
  pages={7066--7085},
  year={2024},
  publisher={Association for Computational Linguistics},
  doi={10.18653/v1/2024.acl-long.381},
  url={https://aclanthology.org/2024.acl-long.381/}
}

@inproceedings{zhang2026marti,
  title={{MARTI}: A Framework for Multi-Agent {LLM} Systems Reinforced Training and Inference},
  author={Zhang, Kaivan and Tian, Kai and Liu, Runze and Zeng, Sihang and Zhu, Xuekai and Jia, Guoli and Fan, Yuchen and Lv, Xingtai and Zuo, Yuxin and Jiang, Che and Wang, Yuru and Wang, Jianyu and Hua, Ermo and Long, Xinwei and Gao, Junqi and Sun, Youbang and Ma, Zhiyuan and Cui, Ganqu and Ding, Ning and Qi, Biqing and Zhou, Bowen},
  booktitle={The Fourteenth International Conference on Learning Representations},
  year={2026},
  url={https://openreview.net/forum?id=E7jZqo0A50}
}

@article{zhang2025lorasa,
  title   = {Low-Rank Agent-Specific Adaptation ({LoRASA}) for Multi-Agent Policy Learning},
  author  = {Zhang, Beining and Kapoor, Aditya and Sun, Mingfei},
  journal = {arXiv preprint arXiv:2502.05573},
  year    = {2025},
  url     = {https://arxiv.org/abs/2502.05573}
}

@misc{grotschla2025agentsnet,
  title         = {{AgentsNet}: Coordination and Collaborative Reasoning in Multi-Agent {LLMs}},
  author        = {Gr{\"o}tschla, Florian and M{\"u}ller, Luis and T{\"o}nshoff, Jan and Galkin, Mikhail and Perozzi, Bryan},
  year          = {2025},
  eprint        = {2507.08616},
  archivePrefix = {arXiv},
  primaryClass  = {cs.MA},
  url           = {https://arxiv.org/abs/2507.08616}
}

@inproceedings{zhao2026strongermas,
  title={{Stronger-MAS}: Multi-Agent Reinforcement Learning for Collaborative {LLM}s},
  author={Zhao, Yujie and Hu, Lanxiang and Wang, Yang and Hou, Minmin and Zhang, Hao and Ding, Ke and Zhao, Jishen},
  booktitle={The Fourteenth International Conference on Learning Representations},
  year={2026},
  url={https://openreview.net/forum?id=IdF6JqXWzx}
}

@article{chen2026unitymas,
  title={{UnityMAS-O}: A General {RL} Optimization Framework for {LLM}-Based Multi-Agent Systems},
  author={Chen, Yiqun and Yang, Wei and Zhang, Erhan and Wang, Shijie and Liu, Qi and Niu, Zechun and Zhang, Bin and Li, Haitao and Li, Rui and Yan, Lingyong and Feng, Jinyuan and Qi, Biqing and Wei, Xiaochi and Gao, Yan and Wu, Yi and Hu, Yao and Mao, Jiaxin},
  journal={arXiv preprint arXiv:2605.26646},
  year={2026},
  url={https://arxiv.org/abs/2605.26646}
}

@inproceedings{chen2026heterogeneous,
  title={End-to-End Optimization of {LLM}-Driven Multi-Agent Search Systems via Heterogeneous-Group-Based Reinforcement Learning},
  author={Chen, Guanzhong and Yang, Shaoxiong and Li, Chao and Liu, Wei and Luan, Jian and Xu, Zenglin},
  booktitle={Proceedings of the 64th Annual Meeting of the Association for Computational Linguistics},
  pages={30319--30338},
  year={2026},
  publisher={Association for Computational Linguistics},
  doi={10.18653/v1/2026.acl-long.1399},
  url={https://aclanthology.org/2026.acl-long.1399/}
}

@inproceedings{yu2020gradient,
  title={Gradient Surgery for Multi-Task Learning},
  author={Yu, Tianhe and Kumar, Saurabh and Gupta, Abhishek and Levine, Sergey and Hausman, Karol and Finn, Chelsea},
  booktitle={Advances in Neural Information Processing Systems},
  volume={33},
  pages={5824--5836},
  year={2020},
  url={https://proceedings.neurips.cc/paper/2020/hash/3fe78a8acf5fda99de95303940a2420c-Abstract.html}
}

@inproceedings{chen2018gradnorm,
  title={{GradNorm}: Gradient Normalization for Adaptive Loss Balancing in Deep Multitask Networks},
  author={Chen, Zhao and Badrinarayanan, Vijay and Lee, Chen-Yu and Rabinovich, Andrew},
  booktitle={Proceedings of the 35th International Conference on Machine Learning},
  pages={794--803},
  volume={80},
  series={Proceedings of Machine Learning Research},
  year={2018},
  publisher={PMLR},
  url={https://proceedings.mlr.press/v80/chen18a.html}
}

@inproceedings{hu2022lora,
  title={{LoRA}: Low-Rank Adaptation of Large Language Models},
  author={Hu, Edward J. and Shen, Yelong and Wallis, Phillip and Allen-Zhu, Zeyuan and Li, Yuanzhi and Wang, Shean and Wang, Lu and Chen, Weizhu},
  booktitle={International Conference on Learning Representations},
  year={2022},
  url={https://openreview.net/forum?id=nZeVKeeFYf9}
}

@article{liao2025marft,
  title={{MARFT}: Multi-Agent Reinforcement Fine-Tuning},
  author={Liao, Junwei and Wen, Muning and Wang, Jun and Zhang, Weinan},
  journal={arXiv preprint arXiv:2504.16129},
  year={2025},
  url={https://arxiv.org/abs/2504.16129}
}

@article{zeng2026when,
  title={When Does Multi-Agent {RL} Improve {LLM} Workflows? Workflow, Scale, and Policy-Sharing Tradeoffs},
  author={Zeng, Yifan and Wu, Yiran and Zhang, Yaolun and Zhao, Wentian and Wan, Kun and Wu, Qingyun and Wang, Huazheng},
  journal={arXiv preprint arXiv:2605.24202},
  year={2026},
  url={https://arxiv.org/abs/2605.24202}
}

@inproceedings{balazy2025loraxs,
  title={{LoRA-XS}: Low-Rank Adaptation with Extremely Small Number of Parameters},
  author={Ba{\l}azy, Klaudia and Banaei, Mohammadreza and Aberer, Karl and Tabor, Jacek},
  booktitle={Proceedings of the 28th European Conference on Artificial Intelligence},
  pages={3194--3201},
  volume={413},
  series={Frontiers in Artificial Intelligence and Applications},
  year={2025},
  publisher={IOS Press},
  doi={10.3233/FAIA251185},
  url={https://doi.org/10.3233/FAIA251185}
}

@inproceedings{aghajanyan2021intrinsic,
  title={Intrinsic Dimensionality Explains the Effectiveness of Language Model Fine-Tuning},
  author={Aghajanyan, Armen and Gupta, Sonal and Zettlemoyer, Luke},
  booktitle={Proceedings of the 59th Annual Meeting of the Association for Computational Linguistics and the 11th International Joint Conference on Natural Language Processing},
  pages={7319--7328},
  year={2021},
  publisher={Association for Computational Linguistics},
  doi={10.18653/v1/2021.acl-long.568},
  url={https://aclanthology.org/2021.acl-long.568/}
}

@inproceedings{wang2025lorapro,
  title={{LoRA-Pro}: Are Low-Rank Adapters Properly Optimized?},
  author={Wang, Zhengbo and Liang, Jian and He, Ran and Wang, Zilei and Tan, Tieniu},
  booktitle={The Thirteenth International Conference on Learning Representations},
  year={2025},
  url={https://proceedings.iclr.cc/paper_files/paper/2025/hash/ea184f920a0f0f8d8030aa1bd7ac9fd4-Abstract-Conference.html}
}

@inproceedings{wang2024loraga,
  title={{LoRA-GA}: Low-Rank Adaptation with Gradient Approximation},
  author={Wang, Shaowen and Yu, Linxi and Li, Jian},
  booktitle={Advances in Neural Information Processing Systems},
  volume={37},
  year={2024},
  doi={10.52202/079017-1741},
  url={https://proceedings.neurips.cc/paper_files/paper/2024/hash/62c4718cc334f6a0a62fb81c4a2095a1-Abstract-Conference.html}
}

@article{ponkshe2024initialization,
  title={Initialization Using Update Approximation Is a Silver Bullet for Extremely Efficient Low-Rank Fine-Tuning},
  author={Ponkshe, Kaustubh and Singhal, Raghav and Gorbunov, Eduard and Tumanov, Alexey and Horv{\'a}th, Samuel and Vepakomma, Praneeth},
  journal={arXiv preprint arXiv:2411.19557},
  year={2024},
  url={https://arxiv.org/abs/2411.19557}
}

@article{feng2026drmas,
  title={Dr.\ {MAS}: Stable Reinforcement Learning for Multi-Agent {LLM} Systems},
  author={Feng, Lang and Zheng, Longtao and He, Shuo and Zhang, Fuxiang and An, Bo},
  journal={arXiv preprint arXiv:2602.08847},
  year={2026},
  url={https://arxiv.org/abs/2602.08847}
}

@article{terry2020revisiting,
  title={Revisiting Parameter Sharing in Multi-Agent Deep Reinforcement Learning},
  author={Terry, Jordan K. and Grammel, Nathaniel and Son, Sanghyun and Black, Benjamin and Agrawal, Aakriti},
  journal={arXiv preprint arXiv:2005.13625},
  year={2020},
  url={https://arxiv.org/abs/2005.13625}
}

@inproceedings{christianos2021selective,
  title={Scaling Multi-Agent Reinforcement Learning with Selective Parameter Sharing},
  author={Christianos, Filippos and Papoudakis, Georgios and Rahman, Muhammad A. and Albrecht, Stefano V.},
  booktitle={Proceedings of the 38th International Conference on Machine Learning},
  pages={1989--1998},
  volume={139},
  series={Proceedings of Machine Learning Research},
  year={2021},
  publisher={PMLR},
  url={https://proceedings.mlr.press/v139/christianos21a.html}
}

@inproceedings{kim2023pruning,
  title={Parameter Sharing with Network Pruning for Scalable Multi-Agent Deep Reinforcement Learning},
  author={Kim, Woojun and Sung, Youngchul},
  booktitle={Proceedings of the 2023 International Conference on Autonomous Agents and Multiagent Systems},
  pages={1942--1950},
  year={2023},
  url={https://arxiv.org/abs/2303.00912}
}

@inproceedings{qin2025gradps,
  title={{GradPS}: Resolving Futile Neurons in Parameter Sharing Network for Multi-Agent Reinforcement Learning},
  author={Qin, Haoyuan and Liu, Zhengzhu and Lin, Chenxing and Ma, Chennan and Mei, Songzhu and Shen, Siqi and Wang, Cheng},
  booktitle={Proceedings of the 42nd International Conference on Machine Learning},
  pages={50246--50268},
  volume={267},
  series={Proceedings of Machine Learning Research},
  year={2025},
  publisher={PMLR},
  url={https://proceedings.mlr.press/v267/qin25c.html}
}

@inproceedings{tessera2025hypermarl,
  title={{HyperMARL}: Adaptive Hypernetworks for Multi-Agent {RL}},
  author={Tessera, Kale-ab Abebe and Rahman, Arrasy and Storkey, Amos and Albrecht, Stefano V.},
  booktitle={Advances in Neural Information Processing Systems},
  volume={38},
  year={2025},
  url={https://openreview.net/forum?id=56CgYnf9Dr}
}

@inproceedings{kopiczko2024vera,
  title={{VeRA}: Vector-Based Random Matrix Adaptation},
  author={Kopiczko, Dawid J. and Blankevoort, Tijmen and Asano, Yuki M.},
  booktitle={The Twelfth International Conference on Learning Representations},
  year={2024},
  url={https://openreview.net/forum?id=NjNfLdxr3A}
}

@article{shao2024deepseekmath,
  title   = {{DeepSeekMath}: Pushing the Limits of Mathematical Reasoning in Open Language Models},
  author  = {Shao, Zhihong and Wang, Peiyi and Zhu, Qihao and Xu, Runxin and Song, Junxiao and Bi, Xiao and Zhang, Haowei and Zhang, Mingchuan and Li, Y. K. and Wu, Y. and Guo, Daya},
  journal = {arXiv preprint arXiv:2402.03300},
  year    = {2024},
  doi     = {10.48550/arXiv.2402.03300},
  url     = {https://arxiv.org/abs/2402.03300}
}

@article{eckart1936approximation,
  title={The approximation of one matrix by another of lower rank},
  author={Eckart, Carl and Young, Gale},
  journal={Psychometrika},
  volume={1},
  number={3},
  pages={211--218},
  year={1936},
  doi={10.1007/BF02288367}
}

@article{yu2025dapo,
  title={{DAPO}: An Open-Source {LLM} Reinforcement Learning System at Scale},
  author={Yu, Qiying and Zhang, Zheng and Zhu, Ruofei and Yuan, Yufeng and Zuo, Xiaochen and Yue, Yu and Fan, Tiantian and Liu, Gaohong and Liu, Lingjun and Liu, Xin and others},
  journal={arXiv preprint arXiv:2503.14476},
  year={2025}
}

@article{yang2025qwen3,
  title={{Qwen3} Technical Report},
  author={Yang, An and Li, Anfeng and Yang, Baosong and Zhang, Beichen and Hui, Binyuan and Zheng, Bo and Yu, Bowen and Gao, Chang and Huang, Chengen and Lv, Chenxu and others},
  journal={arXiv preprint arXiv:2505.09388},
  year={2025}
}

@misc{luo2025deepcoder,
  title={{DeepCoder}: A Fully Open-Source 14B Coder at O3-mini Level},
  author={Luo, Michael and Tan, Sijun and Huang, Roy and Patel, Ameen and Ariyak, Alpay and Wu, Qingyang and Shi, Xiaoxiang and Xin, Rachel and Cai, Colin and Weber, Maurice and Zhang, Ce and Li, Li Erran and Popa, Raluca Ada and Stoica, Ion},
  howpublished = {\href{https://pretty-radio-b75.notion.site/DeepCoder-A-Fully-Open-Source-14B-Coder-at-O3-mini-Level-1cf81902c14680b3bee5eb349a512a51}{DeepCoder Technical Blog}},
  year={2025}
}

@inproceedings{cai2026predictability,
  title     = {On Predictability of Reinforcement Learning Dynamics for Large Language Models},
  author    = {Cai, Yuchen and Cao, Ding and Xu, Xin and Yao, Zijun and Huang, Yuqing and Tan, Zhenyu and Zhang, Benyi and Liu, Guiquan and Fang, Junfeng},
  booktitle = {International Conference on Learning Representations},
  year      = {2026},
  url       = {https://openreview.net/forum?id=SdHmA6BYVJ}
}

@inproceedings{tang2024ladder,
  title={The Ladder in Chaos: Improving Policy Learning by Harnessing the Parameter Evolving Path in a Low-dimensional Space},
  author={Tang, Hongyao and Zhang, Min and Chen, Chen and Hao, Jianye},
  booktitle={Advances in Neural Information Processing Systems},
  volume={37},
  pages={71004--71033},
  year={2024},
  doi={10.52202/079017-2269}
}

@incollection{svd,
  title={Singular value decomposition and least squares solutions},
  author={Golub, Gene H and Reinsch, Christian},
  booktitle={Linear algebra},
  pages={134--151},
  year={1971},
  publisher={Springer}
}

@article{loshchilov2017decoupled,
  title={Decoupled weight decay regularization},
  author={Loshchilov, Ilya and Hutter, Frank},
  journal={arXiv preprint arXiv:1711.05101},
  year={2017}
}

@article{schulman2025lora,
  title   = {{LoRA} Without Regret},
  author  = {Schulman, John and {Thinking Machines Lab}},
  journal = {Thinking Machines Lab: Connectionism},
  year    = {2025},
  month   = sep,
  doi     = {10.64434/tml.20250929},
  url     = {https://thinkingmachines.ai/blog/lora/}
}

@misc{chen2026learningrate,
  title         = {Learning Rate Scaling across {LoRA} Ranks and Transfer to Full Finetuning},
  author        = {Chen, Nan and Villar, Soledad and Hayou, Soufiane},
  year          = {2026},
  eprint        = {2602.06204},
  archivePrefix = {arXiv},
  primaryClass  = {cs.LG},
  url           = {https://arxiv.org/abs/2602.06204}
}
